\documentclass[twocolumn,twocolappendix]{aastex631}
\usepackage{amssymb}
\usepackage{amsmath}
\usepackage{xcolor}
\usepackage{hyperref}
\usepackage{xurl}
\usepackage{placeins}

\usepackage{etoolbox}
\makeatletter
\patchcmd{\HyOrg@appendix}{\onecolumngrid}{\relax}{}{\typeout{APPENDIX PATCH FAILED}}
\patchcmd{\HyOrg@appendix}{\twocolumngrid}{\relax}{}{\typeout{APPENDIX PATCH FAILED}}
\patchcmd{\thebibliography}{\onecolumngrid}{\relax}{}{\typeout{BIB PATCH FAILED}}
\patchcmd{\thebibliography}{\hbox to\textwidth}{\hbox to\columnwidth}{}{\typeout{BIB PATCH FAILED}}
\patchcmd{\thebibliography}{\twocolumngrid}{\relax}{}{\typeout{BIB PATCH FAILED}}
\makeatother

\begin{document}
\makeatletter
\let\frontmatter@title@above=\relax
\let\internallinenumbers\relax
\makeatother

\newcommand\lsim{\mathrel{\rlap{\lower4pt\hbox{\hskip1pt$\sim$}}
\raise1pt\hbox{$<$}}}
\newcommand\gsim{\mathrel{\rlap{\lower4pt\hbox{\hskip1pt$\sim$}}
\raise1pt\hbox{$>$}}}
\newcommand{\Msun}{{\rm M_\odot}}
\newcommand{\IE}{I_{\rm E}}
\newcommand{\fex}{f_{\rm excess}}
\newcommand{\fwb}{f_{\rm wb}}
\newcommand{\kms}{{\rm km~s^{-1}}}

\title{\Large The Deep Euclid Bulge Survey: 150 million stars, the IMF across the bulge, and the discovery of wide binaries}

\shorttitle{The Deep Euclid Bulge Survey}
\shortauthors{Shariat et al.}

\author[0000-0003-1247-9349]{Cheyanne Shariat}
\affiliation{Department of Astronomy, California Institute of Technology, 1200 East California Boulevard, Pasadena, CA 91125, USA}

\author[0000-0002-6442-6030]{Daniel~R.~Weisz}\affil{Department of Astronomy, University of California, Berkeley, CA 94720, USA}\affil{Miller Institute for Basic Research, University of California Berkeley, Berkeley, CA, 94720, USA}

\author[0000-0002-6871-1752]{Kareem El-Badry}
\affiliation{Department of Astronomy, California Institute of Technology, 1200 East California Boulevard, Pasadena, CA 91125, USA}

\author{Andrew E. Dolphin}
\affiliation{Raytheon, 1151 East Hermans Road, Tucson, AZ 85756, USA}
\affiliation{Steward Observatory, University of Arizona, 933 North Cherry Avenue, Tucson, AZ 85719, USA}

\correspondingauthor{Cheyanne Shariat}
\email{cshariat@caltech.edu}

\begin{abstract}
We present a deep photometric and astrometric catalog of the Galactic Bulge with Euclid, containing $\approx$150 million stars over 5.1~deg$^2$ at $\sim0.1''$ resolution. By performing crowded-field photometry of all 16 exposures with {\tt DOLPHOT}, we resolve $\sim3\times$ more stars and reach 2--3~mag deeper than the public Q2 catalog. Using artificial star tests, we quantify the survey sensitivity, finding 50\% completeness at $\IE\approx24$ (AB) in crowded fields and $\IE\approx26.5$ in the sparsest (dustiest) regions. We calibrate stellar positions to the {\it Gaia} DR3 reference frame, reaching a precision of 0.7~mas at $\IE < 20$ and 2.8~mas at $\IE\approx24.3$. After correcting for extinction and incompleteness, the density of G/K stars falls from $\approx6{,}500$~arcmin$^{-2}$ at 200~pc from the Galactic Center to $\approx2{,}700$~arcmin$^{-2}$ at 400~pc. Scaling these densities, we predict that the five Roman bulge fields contain $(1.2$--$2.6)\times10^8$ stars brighter than F146$\,=23$--25. Using our completeness-corrected catalog, we find that the initial mass function is remarkably uniform across the inner bulge.  The IMF slope ranges from $\alpha=-2.31$ to $-2.50$ over 0.66--0.84~$\Msun$, with a mean of $-2.39\pm0.05$.  Combining Euclid with HST images from 2004--2005, we measure 20-year proper motions in two small regions with a precision of $\sim0.1$~mas~yr$^{-1}$. Both regions show an excess of comoving pairs at 1,000--4,100~au, revealing a population of wide binaries in the bulge.  We infer an intrinsic wide binary fraction of $\fwb\approx2\%$ at 1,000--5,000~au, roughly one-third that of the solar neighborhood. This deficit is well explained by disruption from stellar flybys in the dense bulge over $\sim10$~Gyr. This legacy catalog is at roughly the resolution and depth of the Roman Galactic Bulge Time Domain Survey, providing an early astrometric epoch, optical reference and short-baseline light curves for the stars Roman will monitor in the coming decade.
\end{abstract}


\section{Introduction}\label{sec:intro}
Roughly a third of the Milky Way's stellar mass lives in the Galactic bulge \citep{Valenti2016,BlandHawthorn2016}.
{The inner Galaxy, made up of the Bulge and the Bar, contains predominantly old and metal-rich stars extending a few {kpc} from the Galactic center} \citep{Zoccali2003,Clarkson2008} \citep{Wegg2013,BlandHawthorn2016}. Its stellar density is $\sim25$--$100\times$ that of the local Galactic field \citep{Launhardt2002,McKee2015}. The bulge therefore provides a unique environment for studying the formation, evolution, and survival of stars in dense, old environments.

Yet the Bulge's stellar population remains poorly understood. At {the bulge distance} of $\approx8.2$~kpc \citep{GRAVITY2019}, the main-sequence turnoff {has an extinction-corrected visible-band magnitude of $I_{\rm E,0}\approx18.5$}, while a $\sim0.2\,\Msun$ star {has $I_{\rm E,0}\approx26$}. From our vantage point in the disk, this requires searching through 2--7~mag of dust extinction in the optical \citep[e.g.,][]{Surot2020}. A more fundamental limitation is stellar crowding: a $1''$ region can contain several stars, preventing ground-based surveys from resolving most bulge main-sequence stars individually \citep{Beaulieu2026Q2}. Source confusion also limits accurate {\it Gaia} astrometry \citep{Beaulieu2026Q2}, giving uncertain distances. Resolving these stars requires deep, high-resolution imaging from space.

The Euclid Galactic Bulge Survey (EGBS) provides such imaging. In March 2025, {\it Euclid} observed nine contiguous bulge fields with its VIS instrument, {which has} $0.13''$ FWHM and $0.1''$ pixels \citep{Mellier2025,Cropper2025VIS,Beaulieu2026Q2}. Each field received 16 exposures of 400~s each, covering a total of 5.1~deg$^2$ (Figure~\ref{fig:footprint}).
Earlier HST studies of the bulge were mostly pencil-beam surveys. The widest to date -- which targeted the future {{Roman fields}} -- still spans only $\approx20\%$ of the EGBS area \citep{Terry2026THOR}.
Point-source photometry was released in Euclid Quick Data Release 2 (Q2), but {these catalogs} were designed mainly for calibration and were not optimized for crowded fields \citep{Beaulieu2026Q2}. This will inevitably lead them to miss a large fraction of the stellar population, and recovering these stars requires crowded-field point-spread function (PSF) photometry, as developed for HST/JWST surveys of nearby galaxies {\citep{Dolphin2000,Dalcanton2012PHAT,Williams2014,Weisz2024, Weisz2026}} and recently adapted to Euclid \citep{Weisz2026AM1}.

{A deep, completeness-calibrated catalog of bulge stars offers a unique opportunity to study stellar populations in a dense, old environment. It allows us to test whether the stellar initial mass function (IMF) varies across the bulge and whether it differs from that near the Sun. Previous HST measurements of the bulge IMF were limited to small fields \citep{Holtzman1998,Zoccali2000,Calamida2015,Terry2020}.
Whether the IMF varies across the bulge remains uncertain, yet is foundational for modeling the stellar population. We can also search for wide binaries. Stellar companions are common in the solar neighborhood \citep{Raghavan2010,MoeDiStefano2017}, but their abundance in the much denser bulge is poorly known, particularly at wide separations. Together, these measurements can help constrain the bulge's formation, stellar population, and dynamical history \citep{Schiavon2017}.}

The EGBS also serves as a precursor to the Nancy Grace Roman Space Telescope \citep{Beaulieu2026Q2}. Roman's Galactic Bulge Time Domain Survey (GBTDS) will repeatedly image five bulge fields and a sixth at the Galactic Center over six 72-day seasons \citep[Figure \ref{fig:footprint};][]{ROTAC2025}. Forecasts predict the detection of $\approx1{,}400$ bound planets through microlensing \citep{Penny2019} and tens to hundreds of black holes and neutron stars \citep{Lam2026Roman, Eastep2026Roman}. These predictions depend sensitively on the assumed stellar populations and densities toward the bulge. Euclid covers all five Roman bulge fields and extends {over a $4\times$ larger area}, allowing tests of Galactic stellar population models of the inner bulge \citep{Beaulieu2026Q2}. With angular resolution comparable to Roman's \citep{RomanWFI2025},
Euclid also provides an earlier optical imaging epoch for future astrometric studies \citep{Bachelet2022}.

In this paper, we perform crowded field photometry of all nine EGBS fields to construct {\it The Deep Euclid Bulge Survey}\footnote{{The catalog and supporting data are available at \url{https://doi.org/10.5281/zenodo.24666436}.}}. As an extension of the released Q2 EGBS, our catalog contains $\approx150$ million stars down to a limiting magnitude of $I\approx27$, providing $3\times$ more stars (including $10$--$40\times$ more at $I>23$) and reaching $\sim3$~mag deeper than the Q2 release.
The remainder of this paper is organized as follows. Section~\ref{sec:data} describes the catalog and characterizes its completeness. We measure stellar densities in Section~\ref{sec:ms}, constrain the IMF in Section~\ref{sec:imf}, and search for wide binaries in Section~\ref{sec:binaries}. Section~\ref{sec:discussion} discusses our results and their implications for Roman. We summarize our conclusions in Section~\ref{sec:conclusions}.

\section{The Euclid Bulge Catalog}\label{sec:data}

\subsection{Observations}\label{subsec:obs}

\begin{figure}
\centering
\includegraphics[width=\columnwidth]{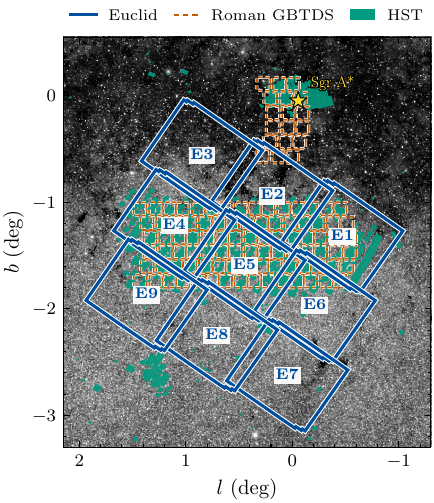}
\caption{The Euclid Bulge Survey footprint on a 2MASS $J$-band image \citep{Skrutskie2006}. {Solid blue lines outline} the nine Euclid VIS fields, compared to the Roman GBTDS fields \citep[{dashed} orange;][]{ROTAC2025}, and all public HST imaging in MAST (green; Section~\ref{subsec:obs}). The star marks the Galactic Center (Sgr~A*). Euclid VIS covers nearly all five GBTDS bulge fields at angular resolution comparable to Roman.}
\label{fig:footprint}
\end{figure}

The EGBS observed nine contiguous fields (E1--E9) on 2025 March 23--24, each with 16 dithered 400~s VIS exposures \citep{Beaulieu2026Q2}. We use the individual science, noise, and flag images from Q2 for all nine fields. Figure~\ref{fig:footprint} shows their locations relative to the Roman GBTDS fields and archival HST imaging. The fields span $-1.0^\circ<l<2.0^\circ$ and $-3.2^\circ<b<0^\circ$, corresponding to projected distances of 0.1--0.45~kpc from the Galactic Center (marked by Sgr~A*). Together, they cover 5.1~deg$^2$, including $\sim100\%$ of the five Roman GBTDS bulge fields, but only a small fraction of the sixth Galactic Center field. {Thirteen percent ($0.65$~deg$^2$) is in at least two fields, and thus have additional exposures.}

The HST coverage in Figure~\ref{fig:footprint} combines all public HST images in the Mikulski Archive for Space Telescopes (MAST), from 114 programs observed between 1991 and 2026. Two of these datasets are central to this work. The THOR survey (GO-17776; PI S.~Terry) imaged 1.1~deg$^2$ of the Roman fields with ACS/WFC and WFC3/UVIS in 2025 \citep{Terry2026THOR}. We use its F606W and F814W {photometric catalogs} to test the depth and astrometry of our catalog.
ACS/WFC images of Stanek's Window \citep{Stanek1998} in 2004 and of the Limiting Window \citep{vandenBerg2009} in 2005 (GO-10009 and GO-10353; PI J.~Grindlay) provide a first epoch 20 years before Euclid, which we use to measure proper motions (Section~\ref{sec:binaries}).

\subsection{Photometry}\label{subsec:phot}

We perform {crowded-field} photometry with {\tt DOLPHOT} v3.1\footnote{{The software and PSF libraries are available at} {\url{http://americano.dolphinsim.com/dolphot/}.}} \citep{Dolphin2000,Dolphin2016}, using its Euclid module \citep{Weisz2026AM1}. We briefly summarize the procedure here and refer readers to \citet{Weisz2026AM1} for further details.
{First, we mask bad pixels flagged in the Q2 data-quality images and estimate the sky background in each exposure. For each field, we align and average the 16 exposures to make a reference image. This image sets the common grid on which {\tt DOLPHOT} combines the signal from the individual exposures and looks for peaks that could be stars. The program subtracts the modeled light of the stars it finds and searches again for fainter stars nearby. It fits one position per star across the exposures and measures the flux on the original pixels of each exposure, accounting for light from neighboring stars. It reports a combined magnitude for each star as well as magnitudes from the individual exposures \citep{Dolphin2000,Weisz2024}.}

The {\tt DOLPHOT} Euclid module uses an empirical PSF library constructed by \citet{Weisz2026AM1} from isolated {\it Gaia} stars in the public Euclid Q1 images, following the effective-PSF method of \citet{AndersonKing2000}. Each VIS detector quadrant has its own PSF model, oversampled by a factor of five and tabulated on a $3\times3$ spatial grid. {\tt DOLPHOT} further adjusts these models using bright, isolated stars in each EGBS exposure to account for differences between the library PSFs and the observed images. To determine these adjustments and the aperture corrections, we run {\tt DOLPHOT} twice in each region. The {first pass} identifies \textit{bona fide} calibration stars, requiring ${\rm S/N}\geq65$ overall, ${\rm S/N}\geq10$ in VIS, and sharpness $\geq-0.04$ \citep[][]{Weisz2026AM1}. The {second pass} uses these stars to measure the PSF residuals and aperture corrections to the standard VIS aperture. We adopt the parameters of \citet{Weisz2026AM1} (Table~\ref{tab:params}), including NoiseMult\,=\,0.125 to account for noise from subtracting bright neighbors and PSFPhotIt\,=\,2 to reduce biases in faint star photometry.
To make the large fields computationally tractable, we divide them into $102''\times102''$ regions with $6.4''$ overlaps, retaining each star only once in the combined catalog. Table~\ref{tab:params} lists the {\tt DOLPHOT} parameters. We adopted $\texttt{RAper}=\texttt{RChi}=3$ pixels, following the Euclid reduction of AM-1 \citep{Weisz2026AM1}. A smaller \texttt{RChi} may reduce the influence of neighboring stars on the fits in the more crowded bulge fields.

The initial catalog contains $204.2$ million sources. To select well-measured point sources, we require ${\rm S/N}\geq5$ and $|{\rm sharpness}|\leq0.2$ following \citet{Weisz2026AM1}\footnote{
We experimented with tighter and looser S/N, {\tt sharp}, and {\tt flag} cuts using injection--recovery tests. Looser cuts gave little improvement in recovery. Tighter cuts reduced photometric uncertainties but discarded more real stars. We therefore retain the adopted cuts as a compromise between completeness and photometric precision.}.
{We apply no VIS crowding cut to avoid discarding real stars in crowded regions. At $\IE=23$--24, requiring crowding $<0.5$~mag increases the fraction of sources matched to HST from 61\% to 70\%, but discards 12\% of the HST-matched sources (Appendix~\ref{app:hst_counterparts}). We provide crowding measurements so users can choose their own cut.}
These cuts retain 169.4 million sources across the nine fields (Table~\ref{tab:fields}), and accounting for stars that appear in more than one field gives $\approx150$ million distinct stars.
Throughout this paper, we denote Euclid VIS magnitudes by $\IE$ and report them on the AB system. The THOR HST F606W and F814W magnitudes are on the Vega system \citep{Terry2026THOR}.

\begin{figure*}
\centering
\includegraphics[width=0.99\textwidth]{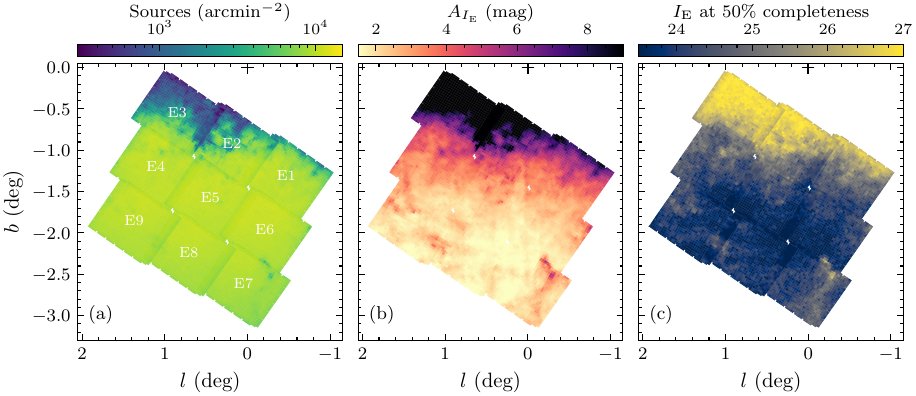}
\caption{Stellar density, extinction, and photometric depth across the EGBS, measured in 7,619 regions of $\approx2.7$~arcmin$^2$ each. (Left) Surface density of stars. (Middle) Mean VIS extinction, $A_{I_{\rm E}}$, at the positions of stars, calculated from the \citet{Surot2020} map as described in Section~\ref{subsec:dust}. (Right) Magnitude at which 50\% of artificial stars are recovered. The plus sign marks the Galactic Center.}
\label{fig:maps}
\end{figure*}

Figure~\ref{fig:maps} shows the {\it observed} stellar surface density, extinction, and 50\% completeness depth across the survey. In the low-extinction fields (E4--E9), the catalog contains $\approx$8,700--10,000 sources per arcmin$^2$, or $\approx$2.5 per square arcsecond. Behind the dust lanes near the Galactic plane, the density falls to $\approx$5,600 per arcmin$^2$ in E2 and $\approx$1,500 in E3. We discuss the depth and extinction in Section~\ref{subsec:ast} and Section~\ref{subsec:dust}.

\begin{deluxetable}{lc}
\tablewidth{0pt}
\tablecaption{{\tt DOLPHOT} parameters\label{tab:params}}
\tablehead{\colhead{Parameter} & \colhead{Value}}
\startdata
\texttt{UseWCS} & 2 \\
\texttt{FitSky} & 2 \\
\texttt{PSFPhotIt} & 2 \\
\texttt{RAper}, \texttt{RChi}, \texttt{RPSF} & 3, 3, 15 \\
\texttt{RSky} & 15--35 \\
\texttt{RSky2} & 4--7 \\
\texttt{apsky} & 20--35 \\
\texttt{MinSep} & 1.5 \\
\texttt{SigFind}, \texttt{SigFinal} & 4.5, 5 \\
\texttt{PSFres}, \texttt{ApCor} & 1, 1 \\
\texttt{NoiseMult} & 0.125 \\
\texttt{SkipSky}, \texttt{CombineChi} & 2, 1 \\
\texttt{PSFresKernel} & blend \\
{\texttt{Force1}} & {0} \\
\texttt{Align} & 2 \\
\enddata
\tablecomments{{See the} \href{https://americano.dolphinsim.com/dolphot/dolphot.pdf}{{\tt {DOLPHOT}} {User's Guide}} {for parameter definitions.}}
\end{deluxetable}

\subsection{Completeness and luminosity functions}\label{subsec:ast}
\subsubsection{Artificial star tests}\label{subsec:asttests}

We measure the completeness and calibrate the photometric errors of our catalog by injecting 2.9 million artificial stars into the individual exposures and recovering them with {\tt DOLPHOT}. In each of the 7,619 photometric regions, we inject 16 stars at random positions in 0.5 mag bins from $\IE=16$ to $28$, one star at a time. We consider a star recovered if {\tt DOLPHOT} finds the source and it passes the same S/N and sharpness cuts as our catalog. Because blending and photometric errors can change the measured magnitude, we record both whether each star is recovered and its recovered magnitude.

\begin{figure*}
\centering
\includegraphics[width=0.99\textwidth]{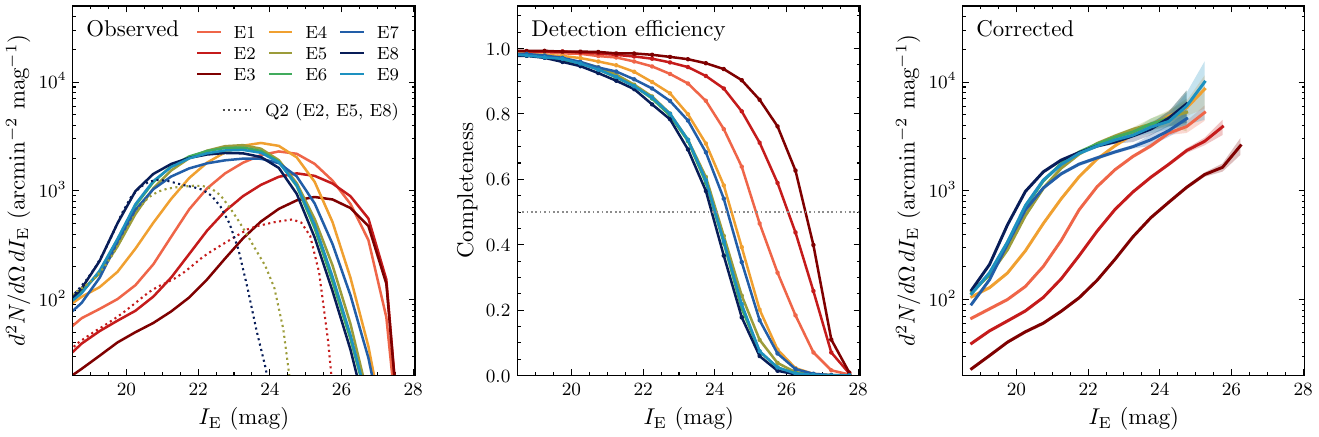}
\caption{Observed and completeness-corrected luminosity functions. {\it Left:} Selected sources per unit area and magnitude in each field. Dotted curves show the public Q2 catalog in E2, E5, and E8. {\it Middle:} Artificial-star recovery fraction, averaged by region area. The dotted line marks 50\% completeness. {\it Right:} Underlying luminosity functions inferred using the full artificial-star response, including photometric errors and blending. Curves extend to the faintest bin in which recovery is at least 1\%.}
\label{fig:lf}
\end{figure*}

Figure~\ref{fig:lf} shows the observed luminosity functions (left) and recovery fractions (middle) for all nine fields. Bright stars saturate at $\IE\lesssim17$--18, and 97--99\% of stars at $\IE=18.5$--19 are recovered. In the crowded, low-extinction fields (E4--E9), the observed luminosity functions turn over near $\IE\approx23$, and the 50\% completeness limits range from $\IE=23.9$ to 24.5. The dustier fields near the Galactic plane (E1--E3) are less crowded and reach 50\% completeness at $\IE=25.1$--26.5 (Figure~\ref{fig:maps}).

\subsubsection{Comparison with HST and Euclid Q2}\label{subsec:q2}

We test the depth of our catalog using 115,217 HST stars in two THOR ACS/WFC fields within E5 \citep{Terry2026THOR}. We search for these stars in both our catalog and the public Euclid Q2 catalogs \citep{Beaulieu2026Q2}, counting a star as recovered if a source lies within $0.1''$ of its HST position. Our catalog recovers 93\% of the HST stars, compared with 47\% for {the previously released Q2 catalog}. The recovery fraction remains above 90\% down to $\IE=23.25$ in our catalog, whereas it falls below 90\% at $\IE=20$ in Q2 (Table~\ref{tab:q2}).

The gain in depth is also apparent in the star counts. Over the same 1,694~arcmin$^2$ of E5, the two catalogs contain similar numbers of stars at $\IE<20$. At $\IE=23$--24 and 24--25, however, our catalog contains $7\times$ and $32\times$ as many sources, respectively. For stars detected in both catalogs, our magnitudes and positions also agree more closely with HST. The positional scatter about HST is smaller by factors of 1.2 at $\IE\approx18$ and 2 at $\IE\approx22$. These improvements reflect differences in how the images are analyzed. {\tt DOLPHOT} fits all 16 exposures jointly, whereas Q2 detects and measures sources separately in each 400~s exposure. Combining 16 exposures alone would improve the depth by $\approx1.5$~mag in uncrowded images. We discuss the additional effects of crowding and the photometric methods in Section~\ref{subsec:whyq2}. {We test the purity of our faint detections by matching sources absent from Q2 to HST stars (Appendix~\ref{app:hst_counterparts}).}

\begin{deluxetable}{lcc}
\tablewidth{0pt}
\tablecaption{Comparison with Euclid Q2 in E5\label{tab:q2}}
\tablehead{\colhead{} & \colhead{This work} & \colhead{Q2}}
\startdata
Sources ($10^6$) & 17.0 & 6.1 \\
LF peak ($\IE$) & 23.1 & 21.9 \\
$\IE$, 90/50\% recovery & 23.25/24.25 & 20.0/22.0 \\
$\sigma_{\rm pos}$, $\IE=18/22$ (mas) & 3.2/4.7 & 3.8/9.1 \\
$\sigma_{\rm mag}$, $\IE=18/22$ (mag) & 0.02/0.06 & 0.03/0.09 \\
\enddata
\end{deluxetable}

\subsubsection{Completeness-corrected luminosity functions}\label{subsec:lf}

{We use the artificial-star tests to reconstruct the {\it intrinsic} luminosity functions. Dividing the observed counts by the recovery fraction alone is insufficient because blending can scatter faint stars into brighter magnitude bins. Instead, the artificial stars give us the probability that a star of a given magnitude is missed or recovered at a different magnitude. We forward model the observed luminosity function by applying these probabilities to a set of intrinsic star counts in 0.5-mag bins. We fit the counts in each bin to reproduce the observations, without assuming a functional form for the intrinsic luminosity function. We do this in 25 regions per field, each $\approx0.025$~deg$^2$.}

Figure~\ref{fig:lf} (right) shows the completeness-corrected luminosity function. The corrected counts continue to rise to the faintest bin in every field. The observed turnover near $\IE\approx23$ in the crowded fields is thus caused by incompleteness. At $\IE=22$--22.5, the corrections increase the counts by 16--20\% in E5--E9 and by $<8\%$ in E1--E3. At $\IE=24$--24.5, these increases reach factors of 2.0--2.9 and 1.2--1.5, respectively.

The corrected counts in E5--E9 agree within a factor of 1.3--1.7 at a given apparent magnitude. The less crowded fields E1--E3 have fewer stars at the same magnitude but reach fainter limits. Extinction also contributes to these differences, as we discuss in Section~\ref{subsec:dust}. We stop each curve at the faintest bin with at least 1\% recovery in every region, reaching $\IE\approx25$ in the crowded fields and $\IE\approx26.5$ in E3. Below 50\% recovery, the corrections become larger and more uncertain, as shown by the wider error bands. We use these corrections and later incorporate dust extinction to measure stellar densities (Section~\ref{subsec:density}) and fit the mass function (Section~\ref{sec:imf}).

\subsection{Astrometry}\label{subsec:astrometry}

{While {\tt DOLPHOT} measures one position per star from its joint fit to the 16 exposures, we independently measure stellar positions in each exposure. This allows us to characterize measurement uncertainties, reject poorly measured positions, and improve the astrometric precision of the catalog.} {We then calibrate the positions} to the {\it Gaia} DR3 {reference frame} \citep{Gaia2023}, following the approach of \citet{Hosek2025} for HST. The procedure has {four} steps:

\begin{enumerate}

    \item {\it {Constructing the astrometric PSFs.}} {We construct one effective PSF per detector quadrant in each field using all 16 exposures \citep{AndersonKing2000}. We select stars with $17.5\leq\IE<21$ that are effectively isolated: all neighbors within $0.8''$ {are at least} 3~mag fainter. We use half of these stars ($936{,}938$ sources across the nine fields) to construct the PSFs and reserve the other half for independent tests. For each star, we extract a sky-subtracted image cutout, using only exposures in which its central pixels are unmasked and unsaturated. Because the stars are centered at different positions within a pixel, their combined measurements allow us to sample the PSF on a grid $4\times$ finer than the detector pixels. We use this PSF to refine the positions and fluxes of the stars.}
    {The PSF stars are well distributed across the field (Appendix~\ref{app:astpsf}).}

    \item {\textit{Positions in each exposure.} After subtracting the modeled neighbors, we fit the position, flux, and background in a $5\times5$-pixel stamp.}

    \item {\it Averaging.} We place the positions into the same reference frame using an affine transformation for each exposure and quadrant, fitted to half of the PSF stars. We average the positions measured in individual exposures, excluding outlier measurements that are $\geq3\sigma$ from the mean.
    Of the 163.9 million stars fitted, 159.2 million (97\%) receive new positions, based on a median of 12 exposures per star. {The typical displacement is $4$ ($1$--$12$)~mas.}
    The remaining stars --  saturated stars and stars with fewer than four successful fits -- retain their {\tt DOLPHOT} positions, which we flag in the catalog.

    \item {\it Calibration to {\it Gaia}.} We propagate the {\it Gaia} positions to the epoch of each field (2025 March 23--24) using their proper motions and parallaxes. As references, we select 620,833 isolated, well-measured {\it Gaia} stars with $17.5\leq\IE<20.5$, ${\rm RUWE}<1.2$, and proper-motion errors $<0.5$~mas~yr$^{-1}$.
    Because each field spans $\approx45'$, a single transformation cannot describe its distortions.
    We thus fit quadratic transformations in overlapping circular regions $6.8'$ across and blend {their corrections to construct a smooth map}. We then place all nine fields into the same astrometric reference frame using an additional linear correction per field, constrained by stars in the field overlaps.

\end{enumerate}

\begin{figure*}
\centering
\includegraphics[width=0.99\textwidth]{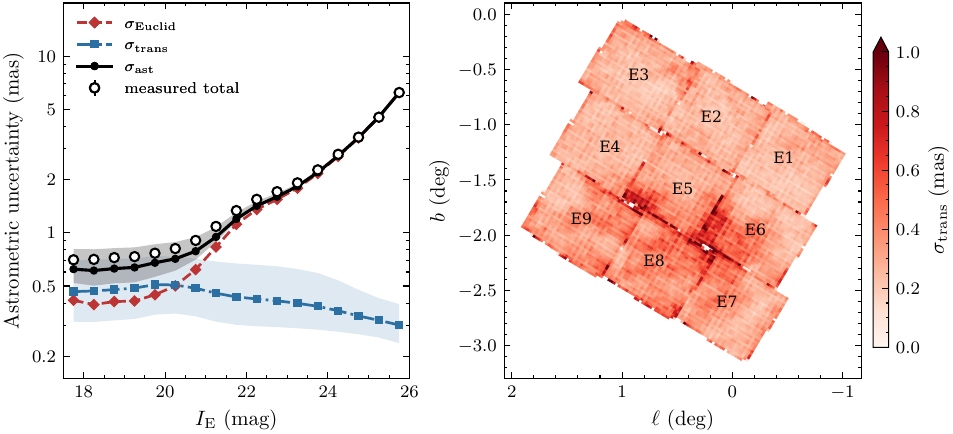}
\caption{Astrometric uncertainty of the catalog. {\it Left:} Uncertainty as a function of magnitude for 7.7 million isolated stars observed in two overlapping fields. Lines show the measurement error ($\sigma_{\rm Euclid}$), the calibration error ($\sigma_{\rm trans}$), and their sum in quadrature ($\sigma_{\rm ast}$). Shaded bands span the 16th--84th percentiles from bootstrap resampling. Open circles show the total uncertainty measured directly from the overlapping fields, with $1\sigma$ errors. {\it Right:} Transformation error ($\sigma_{\rm trans}$) across the survey, which is largest near field edges and in crowded regions. Overall, we achieve a positional precision of 0.7~mas for isolated bright stars ($\IE\approx18$), increasing to 2.8~mas at $\IE\approx24.3$.}\label{fig:astrometry}
\end{figure*}

Figure~\ref{fig:astrometry} and Table~\ref{tab:astrometry} show the resulting astrometric uncertainties. We measure these directly from 7.7 million isolated stars observed independently in two fields. The scatter in their position differences, divided by $\sqrt{2}$, gives the {\it measured} uncertainty of a single position. This test reveals uncertainties of $0.7~$mas at $\IE\approx18$, $0.8$~mas at $\IE\approx20.3$, $1.7$~mas at $\IE\approx22.8$, and $2.8$~mas at $\IE\approx24.3$. The uncertainty ranges from $0.64$ to $0.76$~mas for bright stars and from $2.6$ to $2.9$~mas at $\IE\approx24.3$.
{We also note that the positional scatter is 3--18\% larger within 200 pixels of CCD edges than in the interior. This does not change the average errors reported in Table~\ref{tab:astrometry} because the majority of stars are not near a detector edge.
Also, we estimate the measurement error after aligning the fields locally, so larger-scale offsets that remain in the catalog positions may explain the higher measured scatter at the bright end (Figure~\ref{fig:astrometry}).}

Following \citet{Hosek2025}, we characterize the uncertainty of each position with two terms. The measurement error, $\sigma_{\rm Euclid}$, reflects how precisely we measure a star's position in the Euclid images. The calibration error, $\sigma_{\rm trans}$, reflects how well the transformations to {\it Gaia} are determined by the finite set of reference stars. The two are added in quadrature:
\begin{equation}
    \sigma_{\rm ast} = \sqrt{\sigma_{\rm Euclid}^2 + \sigma_{\rm trans}^2},
\end{equation}
which gives the total astrometric uncertainty.

\citet{Hosek2025} estimate the measurement error from the scatter of a star's positions between exposures, divided by $\sqrt{N}$. This assumes that the errors in different exposures are independent. In our images, this is not the case. For example, the same neighbors blend with a star in every exposure, and the 16 exposures repeat the standard four-point dither pattern four times \citep{Beaulieu2026Q2}, so errors from the PSF model and the pixel phase also recur. These shared errors do not average down with $\sqrt{N}$. When we average 1, 2, 4, 8, or 16 exposures of 0.4 million stars in the E5--E6 overlapping region, {the measurement error ($\sigma_{\rm Euclid}$) approaches a floor of $0.36$~mas} at $\IE\approx18.3$, $1.2$~mas at $\IE\approx22.3$, and $2.5$~mas at $\IE\approx24.3$. As a result, we find that the scatter divided by $\sqrt{N}$ underestimates the measurement error by $1.2$--$2.6\times$.

\begin{deluxetable}{ccccc}[t]
\tablewidth{0pt}
\tablecaption{Astrometric uncertainty\label{tab:astrometry}}
\tablehead{\colhead{$\IE$} & \colhead{$\sigma_{\rm Euclid}$} & \colhead{$\sigma_{\rm trans}$} & \colhead{$\sigma_{\rm ast}$} & \colhead{Measured} \\
\colhead{(mag)} & \colhead{(mas)} & \colhead{(mas)} & \colhead{(mas)} & \colhead{(mas)}}
\startdata
18.0--18.5 & 0.4 & 0.5 & 0.6 & 0.7 \\
20.0--20.5 & 0.5 & 0.5 & 0.7 & 0.8 \\
22.5--23.0 & 1.5 & 0.4 & 1.6 & 1.7 \\
24.0--24.5 & 2.7 & 0.4 & 2.7 & 2.8
\enddata
\end{deluxetable}

We therefore measure $\sigma_{\rm Euclid}$ from stars observed in two overlapping fields, which were taken at different pointings and fall on different detectors and pixel phases. In $1.7'$ cells, we fit a quadratic transformation between the two fields using stars with $\IE<21$, which removes their calibration differences. The robust scatter of the remaining position differences, divided by $\sqrt{2}$, gives $\sigma_{\rm Euclid}$. Blending by a nearby star would still persist in both fields, so this comparison may still miss part of the crowding error.

We measure $\sigma_{\rm trans}$ by repeating the calibration with 100 bootstrap resamplings of the {\it Gaia} reference stars.
This uncertainty is largest near field edges and in crowded regions (Figure~\ref{fig:astrometry}, right). However, the positions measured in overlapping fields disagree more than our error budget predicts. Down to $\IE=25$, matching this scatter requires an additional uncertainty of 0.3--0.6~mas, added in quadrature to $\sigma_{\rm ast}$. Distortions on scales smaller than the local transformations may explain this extra scatter.
{Table~\ref{tab:astrometry} gives the typical total positional uncertainty for isolated stars as a function of magnitude, measured from the field overlaps. For each catalog entry, we report the Gaia calibration uncertainty and, when at least four exposures are usable, the scatter in position across those exposures divided by $\sqrt{N}$.}

Measured positions also depend slightly on the star's color. Across the typical color range of stars in a region (0.06~mag in $G-\IE$), positions shift by up to 1.1~mas in RA and 0.2--0.4~mas in Dec. Independent HST colors from THOR show the same shifts \citep{Terry2026THOR}, but their cause is unknown. The RA shift is common to overlapping fields and cancels in their differences, so it is not included in our uncertainties. It adds a systematic error of up to $1.1~$mas to absolute positions. Since only single-band Euclid photometry is available, we cannot correct individual stars. The shifts should largely cancel in relative proper motions from a second Euclid epoch with the same pointing and orientation. This also highlights that combining Euclid with Roman {will require} a color correction term, which multiband Roman photometry {will provide}.

We test our astrometry against {\it Gaia} and independent HST observations. Note that these comparisons are limited by errors in the reference catalogs, so they are mainly used to test the reference frame developed here. The median offset from {\it Gaia} is at most $0.22$~mas in each field. On $2'$ scales, residual spatial variations are $0.4$--$0.8$~mas beyond measurement noise, compared with $0.9$--$1.3$~mas when we tried with a single linear transformation per field (as opposed to the quadratic transformation used here).
On a star-by-star basis, position differences from {\it Gaia} scatter by $3.0$--$5.8$~mas and increase with crowding. For the cleanest stars (${\rm RUWE}<1.05$, no neighbor within $3''$, and {$G<18.5$}), the scatter falls to $2.1$~mas, close to the $\sim2$~mas expected from the quoted {\it Gaia} uncertainties and our measured errors. The larger scatter of the full sample likely reflects crowding-related errors, including blending \citep{AlonsoLuna2023}.
Against THOR HST positions in the Euclid E5 tile, stars scatter by 3.2~mas at $\IE\approx18.3$ and 5.2~mas at $\IE\approx22.8$. This scatter includes HST measurement errors, registration errors, and stellar motions over the 5--47~days between observations. For the same stars, the original {\tt DOLPHOT} positions scatter by 3.8 and 7.0~mas, and the Q2 positions perform worse still (Table~\ref{tab:q2}).

A second epoch with comparable precision five years later (e.g., from Roman or Euclid) would allow proper motions to be measured to 0.2~mas~yr$^{-1}$ at $\IE\approx18$ and 0.8~mas~yr$^{-1}$ at $\IE\approx24.3$ on the {\it Gaia} reference frame. Relative to neighboring stars, the uncertainties could reach 0.1 and 0.8~mas~yr$^{-1}$, respectively, well below the $\approx2$--$10$~mas~yr$^{-1}$ velocity dispersion of bulge stars \citep{Calamida2015}. Proper motions will be critical for disentangling foreground disk stars from bulge stars.

\subsection{Light curves}\label{subsec:lightcurves}

\begin{figure*}
\centering
\includegraphics[width=0.99\textwidth]{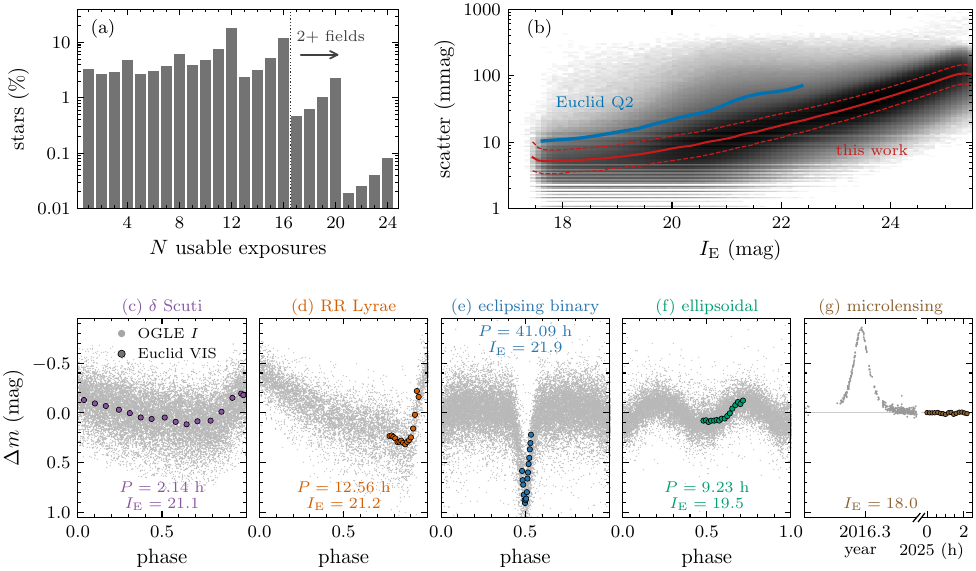}
\caption{Light curves from the Euclid visit. {\it (a):} Number of usable VIS exposures per star with $\IE<24$. {\it (b):} Robust scatter between exposures as a function of magnitude for stars with $\geq 12$ usable exposures; the solid and dashed lines show the median and 16th--84th percentiles. The blue curve shows the median scatter of the public Q2 catalog. Below $\approx3$~mmag, the scatter is quantized by the 0.001~mag precision of the catalog magnitudes. {\it (c--f):} Known OGLE periodic variables folded on their published periods, with one fitted magnitude offset per star. Gray points show OGLE $I$ photometry, and colored points show Euclid VIS. {\it (g):} OGLE photometry of the microlensing event OGLE-2016-BLG-0004 and the Euclid visit in 2025, matched by position. All light-curve panels share the same magnitude scale. Euclid recovers the variability of known stars within a single 2.2~hr visit, and up to a $\sim13$~hour baseline for stars in overlapping fields.}
\label{fig:timedomain}
\end{figure*}

The catalog also provides short VIS light curves from the individual exposures. Each field has $16$ exposures spanning $2.2$~hr, taken as $4$ repeats of a $4$-point dither pattern. Where the dithered footprints of adjacent fields overlap, stars can have up to $24$ usable measurements spanning a $13.6$~hr baseline.
We construct light curves using {\tt DOLPHOT}'s individual epoch measurements for sources with photometric errors  $\sigma_{\rm VIS} \leq 0.2$~mag (approximately ${\rm S/N}>5$), a {\tt DOLPHOT} ${\tt flag}=0$, $|{\rm sharpness}|<0.2$, and ${\tt crowding}<0.5$~mag. The error cut removes less than 0.2\% of measurements of stars with \(\IE<24\), whose typical error per exposure is 0.004--0.05~mag. We estimate the scatter ($\sigma_{\rm VIS}$) of each light curve as its standard deviation, assuming Gaussian noise.

Figure~\ref{fig:timedomain}a shows the number of usable exposures for stars with $\IE<24$. The distribution peaks at $12$, because detector gaps remove all $4$ measurements at that dither position. Overall, 46\% of these stars have  $N_{\rm exp} \geq 12$ usable exposures, rising to 78\% at $\IE=16$--20. About 12\% lie where adjacent fields overlap; combining the two visits gives these stars $N_{\rm exp} = 17$--24 measurements over 13.6~hr, which form the tail of the distribution. Figure~\ref{fig:timedomain}b shows the scatter of stars with $N_{\rm exp} \geq 12$. The median scatter rises from $5$~mmag at $\IE=18$ to $18$~mmag at $\IE=22$ and $50$~mmag at $\IE=24$. For the same stars in E5, the Q2 single-exposure PSF magnitudes have $2$--$3\times$ larger scatter, by $+11$~mmag at $\IE=18$ and $+61$~mmag at $\IE=22$ (Figure~\ref{fig:timedomain}b; Section~\ref{subsec:whyq2}).

To showcase the sorts of variability that these light curves resolve, we compare them with known variables from the Optical Gravitational Lensing Experiment (OGLE; \citealt{Soszynski2014,Soszynski2016,Soszynski2019,Pietrukowicz2020}). We find 5,663 OGLE variables with $N_{\rm exp} \geq 12$. Figure~\ref{fig:timedomain}c--f shows a handful of selected variables, including a $\delta$~Scuti star, an RR~Lyrae star, an eclipsing binary, and an ellipsoidal variable. We fold the Euclid measurements on the published OGLE periods and reference epochs, with one constant magnitude offset between OGLE $I$ and Euclid VIS. {Euclid resolves the variability of the faint stars in panels (c)--(e) in a single visit, with median per-exposure uncertainties of $0.014$--$0.020$~mag, $\sim10\times$ smaller than OGLE.} Figure~\ref{fig:timedomain}g shows the microlensing event OGLE-2016-BLG-0004 \citep{Udalski2003}. Its Euclid counterpart, matched by position, has constant brightness during the 2025 visit. For sources already monitored by OGLE, Euclid provides a later measurement in 2025 at much higher angular resolution. These same observations will provide an earlier epoch for the Roman Galactic Bulge Time Domain Survey, extending its time baseline by several years (Section~\ref{subsec:roman}).

\section{The bulge main sequence}\label{sec:ms}

\subsection{Extinction and the bulge color--magnitude diagram}\label{subsec:dust}

We correct for extinction using the $E(J-K_s)$ map of \citet{Surot2020}, which resolves dust {in the inner galaxy} on scales of $\lesssim10$--20$''$. {They measure reddening from the mean $J-K_s$ color of neighboring red-clump and red-giant-branch stars in the bulge.}
To convert the near-infrared reddening to the VIS band, we adopt the bulge extinction law of \citet{Nataf2013}, with $E(J-K_s)/E(V-I)=0.328$, the median value for their sightlines in E5. This gives the extinction in HST F606W and F814W, which we convert to VIS using a linear fit between the matched Euclid and THOR sources in E5:
\begin{equation}
A_{\IE}=A_{\rm F814W}
+0.295\,(A_{\rm F606W}-A_{\rm F814W}).
\end{equation}
{The map measures the reddening toward the bulge giants. Applying this correction to all stars at a given sky position can overcorrect stars in front of some of the dust and undercorrect stars behind additional dust.}
Figure~\ref{fig:maps} (middle) shows the resulting extinction across the survey, ranging from a mean $A_{\IE}=1.8$~mag in E8 to 7.1~mag in E3 (Table~\ref{tab:fields}).

The adopted extinction law predicts $A_{\IE}=4.08\,E(J-K_s)$. We test this ratio with the red clump in E1--E6, where $A_{\IE}$ spans 3.1--6.7~mag. Across these fields, the clump becomes fainter by 3.94~mag per magnitude of $E(J-K_s)$. This suggests that the extinction could be overestimated by 4--8\% in the dustier fields. We account for this uncertainty by varying the extinction by $\pm10\%$ when fitting for the stellar mass function (Section~\ref{sec:imf}).

\begin{figure}
\centering
\includegraphics[width=\columnwidth]{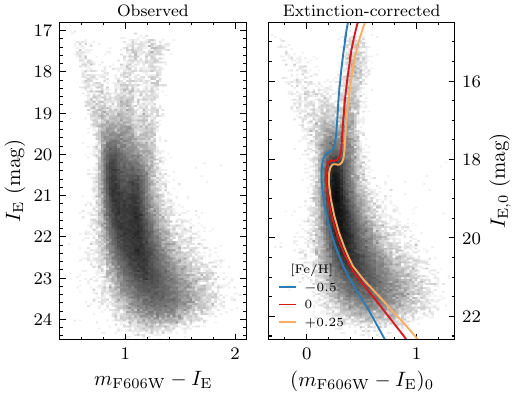}
\caption{HST/Euclid color--magnitude diagram of stars in E5. We show the observed (left) and extinction-corrected CMD (right).
Lines show 10~Gyr PARSEC isochrones \citep{Bressan2012} at 8.2~kpc for [Fe/H]$=-0.5$, 0, and $+0.25$.}
\label{fig:cmd}
\end{figure}

\begin{deluxetable*}{lccccccc}

\tablewidth{0pt}
\tablecaption{Field properties, completeness, and mass-function slopes\label{tab:fields}}
\tablehead{\colhead{Field} & \colhead{$l$} & \colhead{$b$} & \colhead{$\langle A_{\IE}\rangle$} & \colhead{$N_{\rm all}$} & \colhead{$N_{\rm sel}$} & \colhead{$I_{{\rm E},50}$} & \colhead{$\alpha$} \\
\colhead{} & \colhead{(deg)} & \colhead{(deg)} & \colhead{(mag)} & \colhead{($10^6$)} & \colhead{($10^6$)} & \colhead{(mag)} & \colhead{($0.66$--$0.84\,\Msun$)}}
\startdata
E1 & -0.47 & -1.32 & 4.2 & 22.2 & 19.2 & 25.1 & \nodata \\
E2 & 0.19 & -0.94 & 5.5 & 15.6 & 12.4 & 26.0 & \nodata \\
E3 & 0.85 & -0.56 & 7.1 & 10.2 & 7.1 & 26.5 & \nodata \\
E4 & 1.11 & -1.22 & 3.3 & 26.4 & 22.2 & 24.5 & $-2.50\pm0.22$ \\
E5 & 0.45 & -1.59 & 2.6 & 26.6 & 22.7 & 24.0 & $-2.31\pm0.13$ \\
E6 & -0.21 & -1.97 & 2.2 & 26.9 & 22.5 & 24.0 & $-2.44\pm0.12$ \\
E7 & 0.05 & -2.62 & 2.0 & 24.0 & 19.8 & 24.4 & $-2.44\pm0.10$ \\
E8 & 0.71 & -2.25 & 1.8 & 26.2 & 21.6 & 23.9 & $-2.31\pm0.11$ \\
E9 & 1.37 & -1.87 & 2.1 & 26.2 & 22.0 & 24.0 & $-2.42\pm0.11$ \\
\hline
All & & & & 204.2 & 169.4 & &
\enddata
\tablecomments{$l$, $b$ are field centers; $\langle A_{\IE}\rangle$ is the mean VIS extinction from \citet{Surot2020} (Section~\ref{subsec:dust}). $N_{\rm all}$ and $N_{\rm sel}$ are source counts before and after the ${\rm S/N}\geq5$ and $|{\rm sharpness}|\leq0.2$ cuts, including duplicates in overlapping fields. $I_{{\rm E},50}$ is the 50\% completeness limit. $\alpha$ is the IMF slope $dN/dM\propto M^\alpha$ (Section~\ref{sec:imf}).}
\end{deluxetable*}

Figure~\ref{fig:cmd} shows the CMD of 107,073 stars in E5, combining Euclid VIS magnitudes with HST F606W photometry from two THOR ACS/WFC fields \citep{Terry2026THOR}. For this CMD, we correct for reddening using the OGLE-III map of \citet{Nataf2013}. This map measures optical reddening directly, avoiding the conversion from near-infrared reddening required for the VVV map. Its coverage is limited, however, as it covers less than half the survey, including $<15\%$ of E2--E4, at $\approx2'$ resolution. For the full catalog, we therefore use the VVV map, which also has finer resolution ($\lesssim10$--20$''$; \citealt{Surot2020}). The two maps agree to $\approx10\%$ where they overlap.

After correcting for extinction (Figure~\ref{fig:cmd}, right), we find that the bulge main-sequence turnoff lies near $I_{\rm E,0}\approx18.5$, as expected for a 10~Gyr population at 8.2~kpc, with the main sequence extending at least several magnitudes below it. The red giant branch is also visible above the turnoff.
Foreground disk stars create the bright blue plume above the turnoff and the red edge of the main sequence below it \citep{Terry2020}. The blue plume contains younger disk stars, while the redder sequence contains lower-mass disk main-sequence stars. Because these stars are closer and lie in front of some of the dust, applying the full bulge extinction correction makes them too bright and blue. This shows that the CMD alone cannot cleanly separate disk and bulge stars, although we later show that their distinct proper motions provide a more accurate partitioning (Section~\ref{subsec:bulgesel}).

\subsection{Density of main-sequence stars}\label{subsec:density}

\begin{figure*}
\centering
\includegraphics[width=0.99\textwidth]{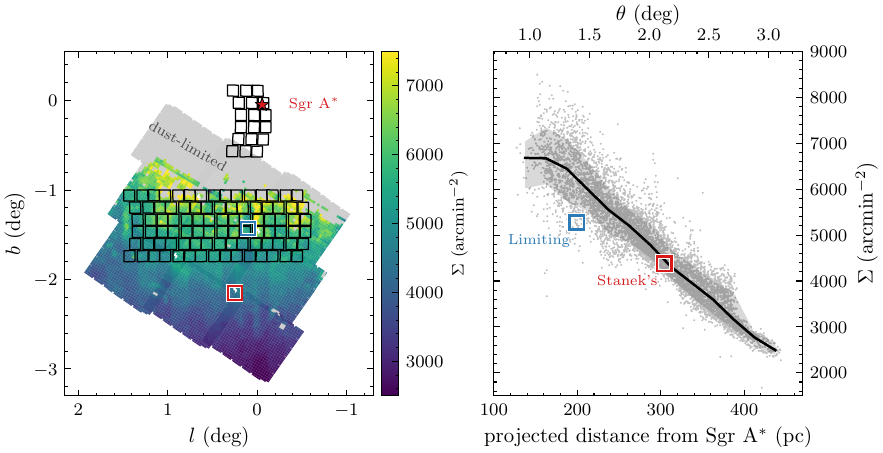}
\caption{Surface density of stars near the bulge main-sequence turnoff. {\it Left:} Completeness-corrected stellar density, $\Sigma$, across the survey for stars near the MSTO ($18.5\leq I_{\rm E,0}<20.5$). Gray regions have less than 50\% completeness in this magnitude range, and thus are excluded. Black outlines mark the five Roman GBTDS bulge fields and the separate Galactic Center field. Blue and red squares mark the Limiting and Stanek's Windows, respectively, and the red star marks Sgr~A*. {\it Right:} Stellar density as a function of distance from the Galactic Center (Sgr~A*), assuming $d=8.2$~kpc, with angular separation on the top axis. Gray points show individual sky patches, while the black line and shaded band show the median and 16th--84th percentiles. Squares show the mean densities within each window. The Roman GBTDS bulge fields have a mean stellar density $\approx5{,}800$ stars per arcmin$^2$.}
\label{fig:density}
\end{figure*}

We measure the surface density of stars near the bulge main-sequence turnoff, selecting $18.5\leq I_{\rm E,0}<20.5$. For a 10~Gyr, solar-metallicity population at 8.2~kpc, this corresponds to masses of $\approx0.75$--$1\,\Msun$. We correct the counts in each magnitude bin for completeness (Figure~\ref{fig:lf}, middle) and sum them in each sky patch. We include only patches with at least $50\%$ completeness across this magnitude range, which covers 92\% of the five Roman bulge fields. The remaining areas are mostly too extincted ($A_{\IE}\gtrsim5$~mag) to detect these stars reliably.

Figure~\ref{fig:density} shows the stellar density across the Euclid Bulge footprint (left panel), revealing rich structure.
{The stellar density increases toward the Galactic Center, with small-scale structure particularly evident near the Galactic plane (Figure~\ref{fig:density}, {left} panel).
Some of the detailed structure may reflect residual errors in the extinction correction, given the large variations in reddening on sub-arcminute scales \citep{Surot2020}.}
From $b=-3^\circ$ to $-1^\circ$, it rises by a factor of $2.4$. In projected distance from Sgr~A* (right panel), the median density falls from $\approx6{,}500$~arcmin$^{-2}$ at 150--200~pc to $\approx2{,}700$~arcmin$^{-2}$ at 400--450~pc, consistent with the trend seen in VVV red clump counts \citep{Valenti2016}.
For comparison, Figure~\ref{fig:density} also marks the densities in Stanek's Window and the Limiting Window, where $\sim20$~yr HST--Euclid proper motions are available (Section~\ref{subsec:pm}). Their densities are $\approx4{,}380$ and $5{,}270$ stars per arcmin$^2$, respectively. The Roman bulge fields have an average stellar surface density of $\approx5{,}800$ stars per arcmin$^2$.

\section{The bulge initial mass function}\label{sec:imf}
The bulge IMF has been measured with HST in a few small fields \citep{Holtzman1998,Zoccali2000,Calamida2015} and constrained with microlensing \citep{Wegg2017,Koshimoto2021}. The Euclid Bulge catalog is by far the largest high {angular} resolution survey of the bulge with measured completeness to date,  $\sim1000\times$ the area of one HST field. This lets us precisely measure the IMF in each field and test whether it varies across the inner bulge.

\subsection{Method}

We measure the IMF by forward modeling the observed VIS magnitude counts, accounting for extinction and incompleteness, following \citet{Calamida2015}. We adopt a fiducial 10~Gyr population at a mean distance of 8.2~kpc \citep{GRAVITY2019}, using MIST v2.5 isochrones \citep{Dotter2016,Choi2016,Dotter2026}. For metallicity, we adopt the bulge distribution at $b=-2^\circ$, modeled as two equal components centered at ${\rm [Fe/H]}=-0.24$ and $+0.28$, with dispersions of $0.27$ and $0.21$~dex \citep{Zoccali2017}. We also include the bulge's line-of-sight depth, using a spread in distance modulus of $0.13$--$0.19$~mag ($0.5$--$0.7$~kpc in distance) measured from the red clump in each field \citep{Nataf2013}. Following \citet{Calamida2015}, we assume that half of all systems are unresolved binaries, with mass ratios drawn from \citet{Duquennoy1991}. Each binary is treated as a single source with the summed flux of both stars. We fit the mass function of single stars and binary primaries, then report the slope for all individual stars, including companions.

We assume a power-law mass function, $dN/dM\propto M^\alpha$. For each sky patch, we use the stellar population model to predict the VIS magnitude distribution, apply the local extinction, and pass the counts through the completeness curve (Section~\ref{subsec:ast}). This accounts for stars that are missed and those that are recovered but measured at the wrong magnitude. We compare the predicted and observed counts in 0.25-mag bins, allowing each patch its own normalization while fitting a common slope $\alpha$ across each field. The model includes the full main sequence above $0.2\,\Msun$ to account for stars scattered into the fitted range. Only patches with at least $50\%$ completeness across the fitted mass interval are included in our fits.

We fit the same mass range, 0.66--0.84~$\Msun$, in six fields (E4--E9). The lower mass limit is chosen such that all retained regions have $>50\%$ completeness above this mass limit, and the upper limit roughly corresponds to the main-sequence turnoff for a $\sim10$~Gyr population.
Since stars are still on the main sequence at 10~Gyr and have lost little mass, their present-day mass distribution is approximately the same as the IMF.
Requiring $>50\%$ completeness above this mass range retains 3,338 usable sky patches covering 2.5~deg$^2$, although only 0.04~deg$^2$ is viable in all of E4. In E1--E3, extinction pushes stars in this mass range below the completeness limit, so we do not fit their IMF.

We estimate the uncertainty in each field's IMF slope ($\alpha$) from three sources,
\begin{equation}
    \sigma_\alpha^2=\sigma_{\rm sp}^2+\sigma_{\rm AST}^2+\sigma_{\rm extra}^2 .
\label{eq:sigma_alpha}
\end{equation}
The first term, $\sigma_{\rm sp}$, is the sampling uncertainty from the stars in the field. We measure it by resampling spatial blocks and refitting, which gives $\sigma_{\rm sp}=0.04$--0.12. The second, $\sigma_{\rm AST}$, comes from the finite number of artificial stars that define the completeness and photometric errors. We measure it by resampling the artificial stars 100 times, which gives $\sigma_{\rm AST}=0.03$--0.16. The third, $\sigma_{\rm extra}$, is an empirical term for any additional error. We set it using six pairs of overlapping fields, where the same stars are measured and fit independently in each field. For the same stars, the two slopes should differ only by $\sigma_{\rm AST}$ ($\sigma_{\rm sp}$ cancels out). Instead, they differ by 0.23 RMS, more than $\sigma_{\rm AST}$ predicts. Adding $\sigma_{\rm extra}=0.09$ reconciles this difference. The total uncertainties are $\sigma_\alpha=0.10$--$0.13$ for most fields and $\sigma_\alpha=0.22$ for E4.

We test the dependence on the stellar population model by changing various assumptions. Changing the age to $8$ or $12$~Gyr shifts the mean slope by $-0.05$ or $+0.08$, respectively. Scaling the extinction by $0.9\times$ or $1.1\times$ changes it by $-0.07$ or $+0.02$, while distances of $7.9$ or $8.5$~kpc change it by $-0.02$ or $+0.01$. Reducing the binary fraction to 30\% shifts the slope by $+0.03$, adopting a flat mass-ratio distribution by $-0.04$, and using a single solar-metallicity isochrone by $+0.06$.

We use the HST/THOR F606W and F814W photometry to predict VIS magnitudes with MIST, BaSTI, and PARSEC. These predictions are 0.16--0.22~mag fainter than our Euclid measurements of the same HST stars.
{The offset could reflect errors in the model colors or in the relative calibration of HST and Euclid.}
We test how this impacts the inferred IMF by brightening the model VIS magnitudes by 0.19~mag and repeating the fits, finding that it only changes the mean slope by $-0.07$. Changing the model family has a larger effect. BaSTI \citep{Hidalgo2018} gives slopes within 0.03 of MIST, whereas PARSEC v1.2S and v2.0 \citep{Bressan2012,Nguyen2022} give slopes steeper by 0.52--0.66 in all six fields.
{The revised outer boundary conditions in PARSEC v1.2S may contribute to this difference, as the empirical correction extends to $T_{\rm eff}\approx4{,}730$~K \citep{Chen2014}, encompassing the low-mass end of our fit. }

Our fits include foreground disk stars. In the two HST windows with proper motions over a 20~yr baseline (Section~\ref{subsec:bulgesel}), where bulge and foreground stars can be separated, disk stars contribute 2--4\% of the stars in the fitted mass range. Removing them changes the slopes by $+0.01$ and $-0.05$, suggesting it has only a small effect in these windows. \citet{Calamida2015} used proper motions to remove disk stars before fitting the IMF. We cannot apply this selection across the full EGBS, where comparable proper motions are unavailable. However,  our tests in the two HST windows suggest that disk contamination has a relatively small effect on the inferred IMF in our mass range.

\subsection{Results}

\begin{figure*}
\centering
\includegraphics[width=0.99\textwidth]{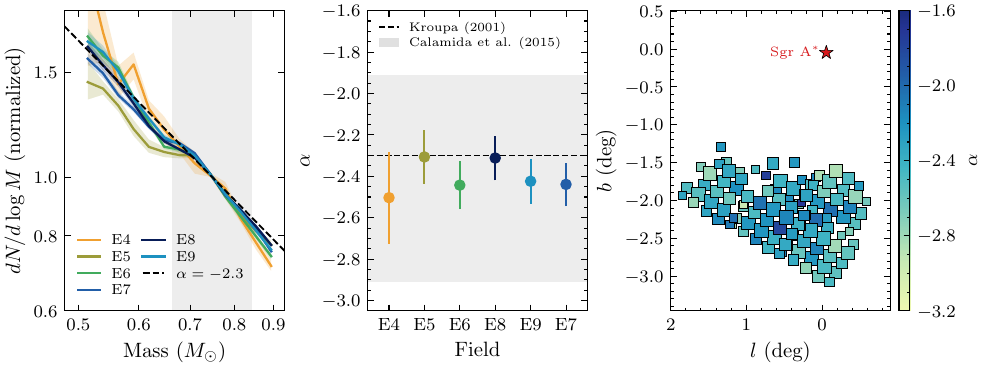}
\caption{Initial mass function across the Galactic Bulge. {\it Left:} Inferred mass functions in six EGBS fields from the forward model; bands show 16th--84th percentiles from resampling each field's regions. Gray shading marks the fitted range (0.66--0.84~$\Msun$). {\it Middle:} IMF slopes with total uncertainties. The dashed line marks the \citet{Kroupa2001} slope, and the gray band the binary-corrected HST bulge result of \citet{Calamida2015}. {\it Right:} Slopes in 109 regions, each $\approx9.5'$ across, colored by $\alpha$. The IMF slopes are consistent across the six fields and agree with the Kroupa IMF over the fitted mass range.}
\label{fig:imf}
\end{figure*}

Figure~\ref{fig:imf} shows the IMF measured across the six fields. Their shapes are similar over the fitted mass range (left). We find slopes of $\alpha=-2.31$ to $-2.50$ over 0.66--0.84~$\Msun$, with an inverse-variance weighted mean of $\alpha=-2.39\pm0.05$ (middle panel; Table~\ref{tab:fields}). Without correcting for unresolved binaries, the inferred slopes are shallower by $\approx0.08$, with slopes of $-2.22$ to $-2.43$. The six fields are consistent with a common slope (middle panel), with an intrinsic field-to-field scatter below 0.14 at 95\% confidence. These fields lie at projected distances of 0.24--0.37~kpc from Sgr~A* (right panel).

The large survey area also allows us to measure the IMF in smaller regions and across most of the inner bulge. Figure~\ref{fig:imf} (right) shows the slopes in 109 regions, each $\sim9.5'$ across. Their typical uncertainty is $\sigma_\alpha=0.23$. The scatter is consistent with a common slope, with no significant trend in projected distance from Sgr~A* ($-0.03\pm0.05$ per 100~pc), latitude, longitude, or stellar density.

However, we find a significant dependence on extinction: the slopes become steeper by $0.35\pm0.07$ per magnitude of $A_{\IE}$, even within individual fields. Across the extinction range of our regions ($A_{\IE}=1.5$--2.9~mag), this corresponds to a variation of $\approx\pm0.25$ in $\alpha$ around the mean. We tested differential extinction within patches, uncertainties in the extinction scale, crowding, recovery near the faint limit, and the wavelength dependence of VIS extinction, but none explains the trend. Foreground disk contamination, which increases at fixed apparent magnitude in dustier fields, or errors in the extinction map or law may contribute.
{We cannot yet distinguish whether this correlation reflects residual measurement systematics or a genuine spatial variation in the bulge IMF.}
Revisiting these measurements with Roman's near-infrared photometry, which is less sensitive to dust, will help clarify if any spatial trends exist.

{Our mean slope over $0.66$--$0.84\,\Msun$, $\alpha=-2.39 \pm 0.05$, is close to the Salpeter or Kroupa IMF value of $-2.35$ or $-2.3$ \citep{Salpeter1955, Kroupa2001}.
Its shape at lower masses remains uncertain, since IMFs with different turnover masses can have nearly the same slope over a narrow interval \citep{ElBadry2017IMF}.
The high-mass IMF slope may be nearly universal as a result of turbulent fragmentation \citep{Hennebelle2008,Hopkins2013IMF}.}
It also agrees with previous HST measurements in smaller HST bulge fields. \citet{Holtzman1998} found $\alpha\approx-2.2$ above $0.7\,\Msun$ in Baade's Window. In the SWEEPS field, \citet{Calamida2015} measured $\alpha=-2.25\pm0.50$ above $0.56\,\Msun$ for single sources, or $-2.41\pm0.50$ after including 50\% unresolved binaries with the same mass-ratio distribution used here. Their BaSTI models give slopes consistent with MIST in our analysis. Note that our uncertainties are $4$--$5\times$ smaller per field, and our 2.5~deg$^2$ coverage allows us to compare the IMF across much of the inner bulge.

Our slopes are steeper than those inferred by \citet{Koshimoto2021} from a joint model of bulge star counts, kinematics, and microlensing. Their best-fit IMF has a break at $0.90^{+0.05}_{-0.14}\,\Msun$ and a slope of $-1.16$ below it, predicting $\alpha\approx-1.2$ over our fitted mass range. However, the lower bound on their break mass ($0.76\,\Msun$) falls within our interval, and differences in the treatment of unresolved binaries complicate a direct comparison between our and their results.

{Previous HST and microlensing studies suggested that the IMF flattens at low masses \citep{Holtzman1998,Zoccali2000,Calamida2015,Wegg2017}. To test for flattening near $0.55~\Msun$, we lower the completeness threshold to 10\%, which lets us include stars down to 0.50--0.55~$\Msun$ in E5--E9.} Fitting a single power law over this wider mass range gives slopes of $-1.95$ to $-2.30$, slightly flatter than the $-2.11$ to $-2.37$ measured over 0.66--0.84~$\Msun$ in the same areas. To check whether this change comes from a flatter IMF at low masses, we fit the stars below 0.66~$\Msun$ separately. These fits give slopes of $-2.1$ to $-3.1$, with uncertainties of 0.1--0.3, and show no consistent flattening. However, injection-recovery tests show that our fits are unreliable at 0.50--0.55~$\Msun$. We therefore cannot establish whether the IMF flattens below our main fitted range given Euclid data only. {Roman's near-infrared imaging will extend these measurements to lower masses and dustier regions.}

{
In summary, we find that the bulge IMF (over 0.66--0.84~$\Msun$) is consistent with a single slope of $\alpha\approx-2.35$ across 2.5~deg$^2$ of the inner bulge, with no measurable variation across fields or with distance from the Galactic center.
For comparison, the slope above the IMF break is $-2.76\pm0.15$ in an LMC field \citep{Legnardi2026LMC}, $-2.17\pm0.11$ in an SMC field \citep{Cohen2026SMCIMF}, and $-1.99^{+0.16}_{-0.22}$ in the metal-poor dwarf Bo\"otes~I \citep{Ding2026BooIMF}. The bulge slope falls between these values despite the different environments. The studies fit different mass ranges and treat unresolved binaries differently, which limits how directly we can compare the slopes \citep[see also][]{Weisz2026}.
}

\section{Wide binaries in the bulge}\label{sec:binaries}

Stellar multiples are common in nearly every stellar population studied, including the solar neighborhood \citep[e.g.,][]{Duquennoy1991,Raghavan2010,MoeDiStefano2017, Moe2019, ElBadry2021}, the Galactic halo \citep[e.g.,][]{Hwang2022H3,Niu2022}, the Galactic center \citep[e.g.,][]{Pfuhl2014,Gautam2024}, open clusters \citep[e.g.,][]{Cordoni2023}, globular clusters \citep[e.g.,][]{Sollima2007,Milone2012}, the Magellanic Clouds \citep[e.g.,][]{Moe2013}, ultra-faint dwarf galaxies \citep{Spencer2018,Minor2019,Safarzadeh2022,Shariat2025}, Local Group dwarf galaxies \citep{Gull2025}, and nearby spiral galaxies \citep{Shariat2026M51}, to name a few examples.

The binary population of the Galactic field has been characterized extensively, and binary fractions have even been measured for stars in the Galactic center \citep[e.g.,][]{Pfuhl2014,Gautam2024}. In contrast, the binary fraction of the bulge population remains virtually unconstrained \citep{Calamida2015}. This population is dense, old, and diverse: its stars span more than a dex in metallicity \citep[e.g.,][]{Zoccali2017}, several Gyr in age \citep[e.g.,][]{Bensby2017},  and some may have formed in clusters that have since dissolved \citep[e.g.,][]{Schiavon2017}, both leaving imprints in the binary population  \citep[e.g.,][]{Moe2019}. While Roman's Galactic Bulge Time Domain Survey will search for photometric and astrometric binaries for relatively close (unresolved) binaries \citep{ROTAC2025, Lam2026Roman,Eastep2026Roman}, Euclid and archival HST images already enable searches for wide (resolved) binaries.

Wide binaries are weakly bound, so encounters with passing stars and compact objects can disrupt them \citep{BinneyTremaine2008,Shariat2025}. Their abundance and separations thus reflect both their formation history and their subsequent dynamical evolution. In the bulge, however, {binary components} thousands of au apart are only a few tenths of an arcsecond separated on the sky, and most of these `visual pairs' will be unrelated stars given the extreme crowding. Proper motions (PMs) can {help separate} the two. Bulge stars have a 1D velocity dispersion of $\approx3$~mas~yr$^{-1}$ \citep[$\approx120~\kms$;][]{Terry2020}, whereas a binary at 2,000~au has relative orbital motion $\lesssim1~\kms$ ($\approx0.02$~mas~yr$^{-1}$). We therefore search for an excess of comoving pairs using a $\approx20$~yr astrometric baseline in the bulge from HST and Euclid.

\subsection{Proper motions over 20 years}\label{subsec:pm}

\begin{figure*}
\centering
\includegraphics[width=0.99\textwidth]{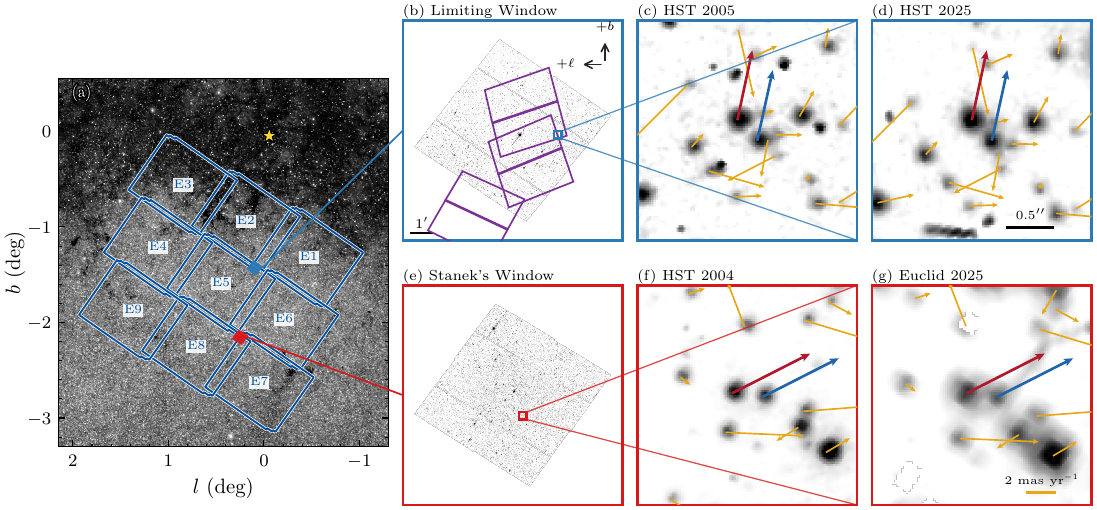}
\caption{Examples of comoving pairs in the Bulge from $20$~yr proper motions. {\it (a):} The 9 Euclid fields on a 2MASS $J$-band image, with the Limiting Window (blue) and Stanek's Window (red). The star marks Sgr~A*. {\it (b, e):} HST images of each window, with purple outlines showing the 2025 THOR coverage. {\it (c, d):} A close pair in the Limiting Window observed by HST in 2005 and 2025. {\it (f, g):} A pair in Stanek's Window observed by HST in 2004 and Euclid in 2025. The pairs are separated by $0.31''$ and $0.33''$, with relative proper motions of 0.07 and 0.11~mas~yr$^{-1}$. Arrows show motions relative to the bulge, scaled to 150~yr: red and blue for the pairs, yellow for neighboring stars. Both pairs move together, unlike their other neighbors, making them wide binary candidates.}\label{fig:wb_zoom}
\end{figure*}

We measure PMs in two low-extinction bulge fields with archival HST imaging: historically called `Stanek's Window' \citep{Stanek1998} and the `Limiting Window' \citep{vandenBerg2009}. Figure~\ref{fig:wb_zoom} (a) shows their locations within the EGBS. HST observed Stanek's Window at $(l,b)=(0.25^\circ,-2.15^\circ)$ in February 2004 (GO-10009) and the Limiting Window at $(0.10^\circ,-1.43^\circ)$ in August 2005 (GO-10353), using ACS/WFC in F435W and F625W. For Stanek's Window, Euclid provides the second epoch 21.1~yr later. For the Limiting Window, we instead use the 2025 THOR ACS/WFC images in F606W and F814W, giving a baseline of 19.6--19.8~yr \citep{Terry2026THOR}. THOR (HST) also resolves pairs down to $0.11''$, which Euclid measures less reliably due to a slightly poorer angular resolution.

We reduce the CTE-corrected HST images with {\tt DOLPHOT}'s ACS module \citep{Dolphin2000}. We align the two epochs using cubic polynomial transformations, matching each 2004 ACS chip to Euclid in Stanek's Window and each THOR pointing to the corresponding 2005 chip in the Limiting Window. The transformations use reference stars with $18\leq\IE<21.5$ or $17\leq m_{\rm F814W}<21$, respectively.
{
The alignment stars are predominantly bulge members and define our initial proper-motion zero point. We then subtract the median motion of stars with $I_0\geq19$ in each window (Section~\ref{subsec:bulgesel}), so the reported proper motions are in the reference frame of the bulge population.
}
We match stars between the two epochs using a positional tolerance of 150~mas, which allows motions of up to $\sim7.5$~mas~yr$^{-1}$, still $\approx3\times$ larger than the bulge velocity dispersion. For bright stars in Stanek's Window, we increase the matching radius to $450$~mas. Each PM is measured from the position difference between the two epochs.

We measure relative PM uncertainties from pairs measured twice independently, including (a) on overlapping HST chips or pointings, or (b) with both THOR and Euclid as the second epoch. The pair's true motion cancels in the difference, which therefore measures the noise. For stars within $2''$ of each other, the HST--Euclid uncertainty is 0.11~mas~yr$^{-1}$ at $\IE=18$--21 and 0.27~mas~yr$^{-1}$ at $\IE=21$--23, measured in the Limiting Window and applied to both windows.
For the two HST epochs, the corresponding uncertainties are at least 0.10 and 0.15~mas~yr$^{-1}$. These are $10$--$30\times$ smaller than the bulge velocity dispersion. In the Limiting Window, proper motions measured using Euclid also agree with the HST-based measurements to 0.08--0.12~mas~yr$^{-1}$ per star at $\IE=18$--21. Figure~\ref{fig:wb_zoom} shows one candidate wide binary in each window. The pairs are $0.31''$ and $0.33''$ apart, with relative proper motions of 0.07 and 0.11~mas~yr$^{-1}$. Both stars in each pair move together, unlike many of their unrelated neighbors.

\subsection{Selecting bulge stars}\label{subsec:bulgesel}

\begin{figure*}
\centering
\includegraphics[width=0.99\textwidth]{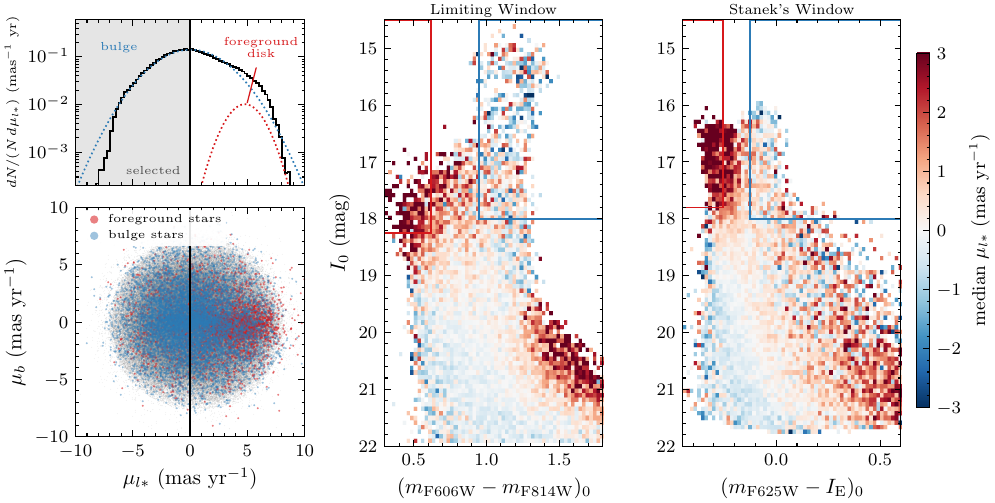}
\caption{Separating bulge and foreground disk stars using proper motions. Proper motions are shown relative to the median motion of bulge stars. {\it Top left:} Longitude proper-motion distribution for stars with $18\leq I_0<21$, with fitted bulge (blue) and disk (red) components. Gray shading marks the selected primaries ($\mu_{l*}<0$). {\it Bottom left:} Proper motions of selected primaries (gray) and stars in the foreground (red) and bulge (blue) regions marked in the color--magnitude diagrams. {\it Middle and right:} Extinction-corrected color--magnitude diagrams of the Limiting and Stanek windows, colored by median $\mu_{l*}$. Proper motions can be used to separate foreground stars from bulge stars.}
\label{fig:wb_select}
\end{figure*}

We separate bulge stars from the foreground disk in four steps using their measured PMs (Figure~\ref{fig:wb_select}). First, we correct the CMDs for extinction. In Stanek's Window, we apply the extinction of Section~\ref{subsec:dust}, which gives a median reddening of 0.43~mag in $m_{\rm F625W}-\IE$. In the Limiting Window, we use $\IE\approx m_{\rm F814W}+0.95$, with extinction from \citet{Surot2020} and the extinction ratios of \citet{Nataf2013}. The dust-corrected CMDs show two populations above the bulge turnoff (middle and right panels): a bright blue plume and the bulge subgiant/giant branches. The plume contains foreground disk stars near their main-sequence turnoff, which lie closer than the bulge and so appear brighter than the bulge turnoff \citep{Clarkson2008,Calamida2015}. Nearby lower-mass disk dwarfs also form the red edge of the main sequence, because they reach the same apparent magnitude as bulge stars but are intrinsically cooler \citep[][]{Terry2020}.

Second, we use bright stars to measure the PMs of the disk
and bulge populations. We subtract the median motion of stars with $I_0\geq19$ in each window, separately in longitude and latitude. These stars are predominantly bulge members, so the bulge population is centered near zero in Figure~\ref{fig:wb_select}. We outline the blue plume and the giant branches with boxes on each diagram and plot the PMs of the stars inside them (bottom left). Foreground disk stars
rotate with the Milky Way's disk, producing a positive longitude motion relative to bulge stars, which cluster near $l=0^\circ$ and have little net transverse motion \citep[e.g.,][]{Clarkson2008,Calamida2015}. A two-component fit to all stars with $I_0<18$ gives a disk component at $\mu_{l*}=+4.6$ and $+5.0$~mas~yr$^{-1}$ in the two windows, with dispersions of 1.3--1.4~mas~yr$^{-1}$ (Figure \ref{fig:wb_select}, bottom left). Bulge stars are centered near zero, with dispersions of 2.7 and 2.6~mas~yr$^{-1}$ in longitude and latitude.

{Third, to estimate the residual disk contamination after our proper-motion cut, we measure the disk fraction among candidate wide-binary primaries before applying the cut.}
The primaries are main-sequence stars with $18\leq I_0<21$ -- from the bulge turnoff to 3~mag below it -- where disk and bulge stars overlap in color. We also restrict the sample to stars with reliable proper motions, using observed magnitudes of $19\leq\IE<22$ in Stanek's Window and $18.05\leq m_{\rm F814W}<22.05$ in the Limiting Window. We fit their proper motions with two 2D Gaussians, one for the disk and one for the bulge. We fix the disk's mean motion and dispersion to the bright-star values and fit the bulge parameters and disk fraction. This assumes that faint disk stars have the same PM distribution as bright disk stars. The fit assigns $3.4\%$ and $3.6\%$ of the primaries to the foreground disk in the Limiting and Stanek's Windows, respectively (Figure~\ref{fig:wb_select}, top left).

Finally, we keep primaries with $\mu_{l*}<0$ relative to the bulge. This keeps roughly half the bulge stars and $<0.1\%$ of the {fitted} disk component, leaving 43,225 primaries in the Limiting Window and 62,658 in Stanek's Window. To find companions around these primary stars, we require only that they move with their primary ($\Delta \mu \leq 0.5$~mas~yr$^{-1}$).

{To test for residual foreground contamination, we apply a stricter proper-motion cut ($\mu_{l*}<-2$~mas~yr$^{-1}$; \citealt{Calamida2015}) and find a wide-binary fraction consistent with our fiducial estimate (Appendix~\ref{app:wbsys}).}
As an illustration, if 5\% of the selected primaries were such stars, and they had the companion rate we measure for disk-like primaries, they would supply 10\% and 3\% of the companion excess in the Limiting and Stanek's Windows.

\subsection{Comoving companions}\label{subsec:cpm}

\begin{figure*}
\centering
\includegraphics[width=0.99\textwidth]{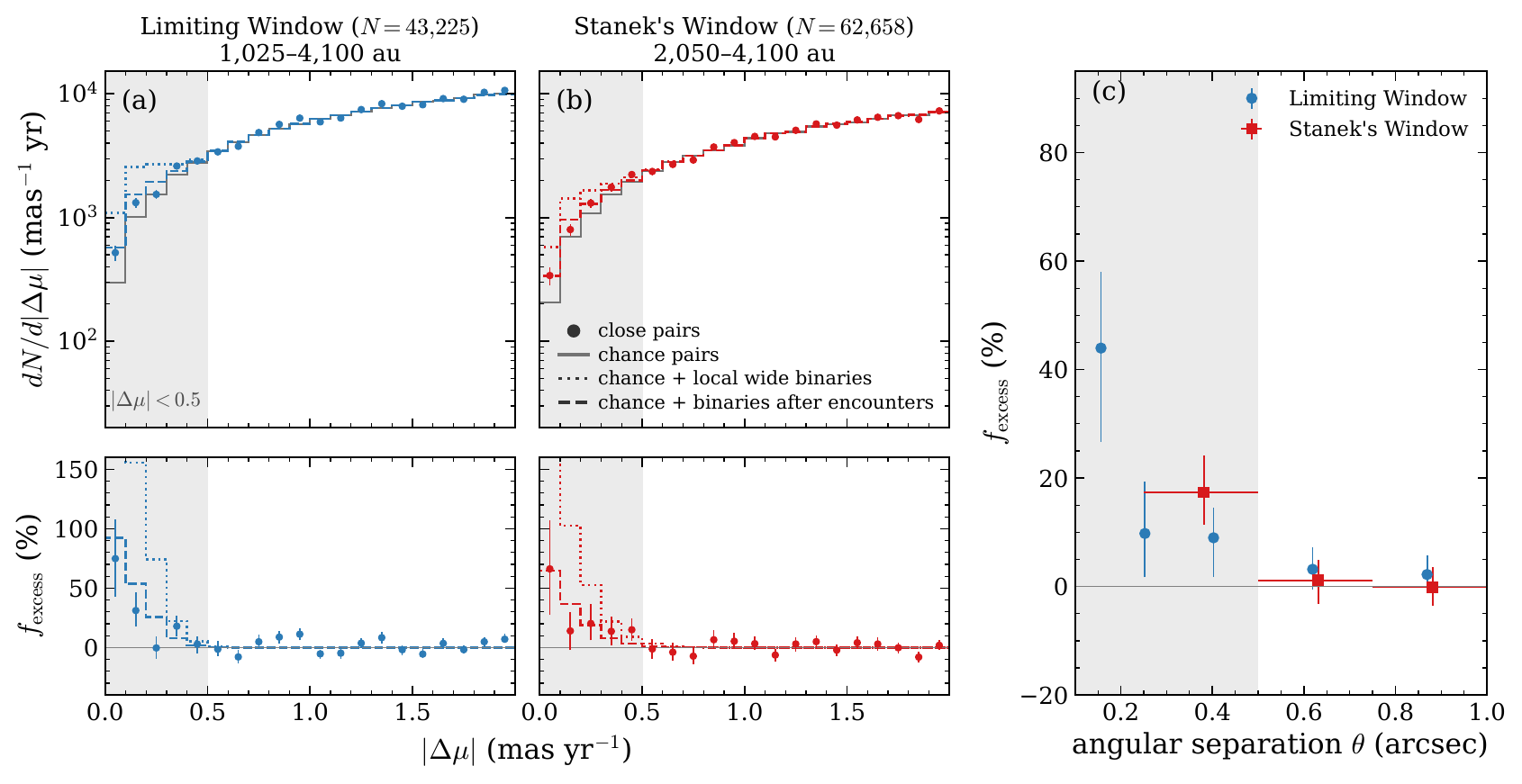}
\caption{Wide binaries in the Galactic bulge. {\it (a, b), top:} Distribution of proper motion differences ($|\Delta\mu|$) between pairs with companions within 2~mag of their primaries in the Limiting Window (left) and Stanek's Window (right). Points show observed pairs, and the gray curve shows the expected number of chance alignments, measured from unrelated neighbors at $1$--$2''$. Dotted curves show the binaries expected if bulge stars had the same wide-binary population as stars near the Sun \citep{ElBadry2021}. The dashed curve shows those binaries after 10~Gyr of disruption by stellar encounters (Section~\ref{subsec:wbenv}).
{\it (a, b), bottom:} Fractional excess of observed pairs over chance alignments, $f_{\rm excess}$. Error bars show $\sqrt{N}$ and bootstrap intervals. The shaded region marks comoving pairs, $|\Delta\mu|<0.5$~mas~yr$^{-1}$. {\it (c):} Fractional excess of comoving pairs ($|\Delta\mu|<0.5$~mas~yr$^{-1}$) as a function of angular separation ($\theta$), with bootstrap errors. Shading marks the separation range used to infer the wide-binary fraction. Both windows show an excess of comoving pairs beyond chance alignments, concentrated at $\theta < 0.5''$, revealing a population of wide binaries in the Galactic bulge.}\label{fig:wb_excess}
\end{figure*}

We search for wide binaries by comparing the number of close, comoving pairs with that expected from chance alignments. Around each primary, we count neighbors within 2~mag in F814W or $\IE$ that have measured PMs. We search separations of $0.125$--$0.5''$ (1,025--4,100~au) in the Limiting Window and $0.25$--$0.5''$ (2,050--4,100~au) in Stanek's Window, assuming a distance of 8.2~kpc.
We test whether close pairs are properly recovered in the spatial cross-matching that was used to derive PMs.
Using positions and PMs from real stars, we move pairs to smaller separations and check whether each star is correctly matched to itself between epochs.
The estimated recovery is 79\% at $0.125$--$0.16''$ in the two HST epochs and $>96\%$ beyond $0.2''$. Recovery is less reliable for pairs involving Euclid at $\lesssim0.25''$, so we restrict Stanek's Window to separations $>0.25''$ and treat any remaining incompleteness as a systematic uncertainty.

We estimate chance alignments using neighbors at $1$--$2''$, which are almost all unrelated stars. We use their $\Delta \mu$ distribution to predict how many close pairs would appear comoving by chance. We scale this distribution to match the number of close pairs with relative PMs of $0.8$--$3$~mas~yr$^{-1}$, where genuine binaries contribute little. We estimate uncertainties by resampling $20''$ blocks of primaries and report the 16th--84th percentile intervals.

Figure~\ref{fig:wb_excess} reveals an excess of close pairs at $|\Delta\mu|<0.5$~mas~yr$^{-1}$ in both windows, using companions within 2~mag of the primary. The Limiting Window contains $886$ pairs compared with $785$ expected by chance, while Stanek's Window contains $644$ compared with $549$ expected by chance. These correspond to excesses of $101^{+36}_{-42}$ and $95^{+34}_{-36}$ pairs. The excess is strongest at $\Delta \mu \leq0.1$~mas~yr$^{-1}$, where close pairs outnumber chance alignments by a factor of $\approx2$.
{The excess is concentrated at small angular separations (Figure~\ref{fig:wb_excess}c), as expected for wide binaries \citep[e.g.,][]{Shariat2025}. Examining separation and relative proper motion jointly, we find that the observed-to-expected pair ratio is largest in the smallest separation bin at $|\Delta\mu|<0.1$~mas~yr$^{-1}$, reaching $3.9\times$ and $2.0\times$ in the Limiting and Stanek's Windows, respectively, in the smallest separation bin (Appendix~\ref{app:pairmap}).}

The excess increases as we include fainter companions. Within $\Delta m = 1$, 2, and 3~mag of the primary, the combined excess in the two windows is $124$, $196$, and $240$ pairs, or $\approx2.9$, $3.7$, and $4.6\sigma$ above chance alignments. Beyond 3~mag, it stops increasing because fainter companions fall below the detection limit.
{At every $\Delta m$, the excess is concentrated at $|\Delta\mu|<0.5$~mas~yr$^{-1}$ and $\theta<0.5''$ ($\approx4{,}100$~au).}
To estimate the binary fraction (see Section \ref{subsec:wbf}), we consider only companions with $\Delta m \leq 2$~mag. Using companions with $\Delta m \leq 1$~mag gives the same result, but with $\sim20\%$ larger uncertainties. Fainter companions  ($\Delta m \geq 3$~mag) approach $\IE\approx23$, where their recovery and proper-motion errors are less certain.

\subsection{Wide binary fraction}\label{subsec:wbf}

We now calculate the wide binary fraction ($\fwb$) in the bulge and compare its abundance to the solar neighborhood. We do this by predicting how many comoving companions we would detect if bulge stars had the same wide-binary population as nearby stars. Then, we define the ratio of the observed excess to this prediction $R$. A value of $R=1$ means the bulge has as many wide binaries as the solar neighborhood.

We construct a synthetic bulge population using a \citet{Kroupa2001} IMF, 10~Gyr MIST v2.5 isochrones (including evolved stars), and the bulge metallicity distribution of \citet{Zoccali2017}. We draw stellar distances from the barred bulge model of \citet{Wegg2013}, with scale lengths of 0.70, 0.44, and 0.18~kpc and its long axis inclined by $27^\circ$ to the line of sight. Both stars in a binary share an extinction drawn from the \citet{Surot2020} map. We assign companions above $0.1\,\Msun$ to a fraction $F$ of systems, with mass ratios $p(q)\propto q^{-1.3}$ above $q=0.5$ and flat below \citep{ElBadry2019twins}, and projected separations $dN/ds\propto s^{-1.6}$ from $500$ to $50{,}000$~au \citep{ElBadryRix2018}. We then match the observed distributions of primary magnitude and extinction, then apply the same magnitude limits, separation cuts, pair-recovery losses, and proper-motion errors as in the data (Section~\ref{subsec:cpm}).

To compare the model with the data, we pass each simulated binary through the same selection as the observed pairs.
This includes:
\begin{enumerate}
    \item {\it Magnitude limit:} the primary stars must satisfy the magnitude limits of Section~\ref{subsec:bulgesel}. These are $18\leq I_0<21$ in Stanek's Window or $18.05\leq m_{\rm F814W}<22.05$ in the Limiting Window.

    \item {\it Contrast:} the companion must lie within 2~mag of its primary, in F814W for the Limiting Window and in $\IE$ for Stanek's Window.

    \item {\it Measured proper motion:} the companion must have a measured proper motion. We assign PM uncertainties based on their apparent magnitude, taken from the data.

    \item {\it Resolved:} the pair must be resolved, with the recovery fraction at each separation measured empirically (Section~\ref{subsec:cpm}).

    \item {\it Common proper motion:} after adding proper motion errors, we identify how many true binaries satisfy $|\Delta\mu| \leq 0.5$~mas~yr$^{-1}$.

\end{enumerate}
The product of these probabilities gives the expected number of detected companions.

Before applying this selection function, we must set how many wide binaries the intrinsic model population contains. We set this number by calibrating our model to the local wide binaries. This is done by counting companions around nearby stars with the same contrast and separation limits as in the bulge, comparing it to the model's prediction for the local population, and scaling the model to match. We use the {\it Gaia} catalog of \citet{ElBadry2021} and select 220,851 main-sequence stars with $4.5\leq M_G<6$ (0.8--0.95~$\Msun$), parallaxes $\varpi>4$~mas ($d\leq250$~pc), $\varpi/\sigma_\varpi>10$, and chance-alignment probabilities below $1\%$. We count companions within 2~mag at separations of 1,640--2,600~au, requiring consistent parallaxes and tangential velocities. These companions have $G<15$ and $\theta\geq6''$, where {\it Gaia} DR3 is nearly complete \citep[e.g.,][]{ElBadry2024}. We find that $\sim0.5\%$ of nearby stars have a companion that satisfies these cuts. The exact rate depends on the band used for the 2~mag limit: 0.49\% in {\it Gaia} $G$ and 0.54\% in $G_{\rm RP}$. Euclid's VIS band lies between the two, so we adopt the average, $0.52\%$, and take half the difference ($0.026\%$) as a systematic uncertainty.
Making the same measurement with a toy model of the local population -- using solar-metallicity MIST isochrones \citep{Dotter2016,Choi2016}, constant star formation over 0.5--10~Gyr, and a 7.1\% binary fraction at 1,000--10,000~au \citep{Raghavan2010,Hwang2021} -- predicts that $0.56\%$ of stars have a qualifying companion, $1.08\times$ above the measured rate. We therefore scale the model companion counts down by $8\%$, so that the model reproduces the local rate, and that $R=1$ means the bulge has the same companion rate as nearby stars.

With this calibration, placing the local wide binary population in the Galactic bulge would produce 415 and 218 detectable companions in the Limiting and Stanek's Windows, respectively.
Comparing this to the observed excesses (Figure~\ref{fig:wb_excess}) {gives} $R=0.24$ (0.14--0.33) and $0.44$ (0.27--0.60), or $R=0.29\pm0.08$ combined (Figure~\ref{fig:wb_fraction}). Thus, the bulge contains $\sim30\%$ as many wide companions as expected for a solar-neighborhood-like population.

We convert this into a wide binary fraction, $\fwb$, defined as the fraction of stars in our selection with a companion at 1,000--5,000~au, by finding the $\fwb$ values that reproduce the observed excess, within uncertainties (see Appendix~\ref{app:binarydistributions} for details).
We obtain $\fwb=1.5\%$ (0.9--2.1\%) in the Limiting Window and $2.8\%$ (1.7--3.8\%) in Stanek's Window, or $1.9\%$ (1.3--2.3\%) combined\footnote{Other choices for the chance alignments, separation range, and age change $\fwb$ by up to a factor of two (Appendix~\ref{app:wbsys}).}, compared with $5.9\pm0.6\%$ near the Sun \citep{Hwang2021}.

\subsection{Comparison to other environments}\label{subsec:comp_to_neighborhood}

\begin{figure}
\centering
\includegraphics[width=0.99\columnwidth]{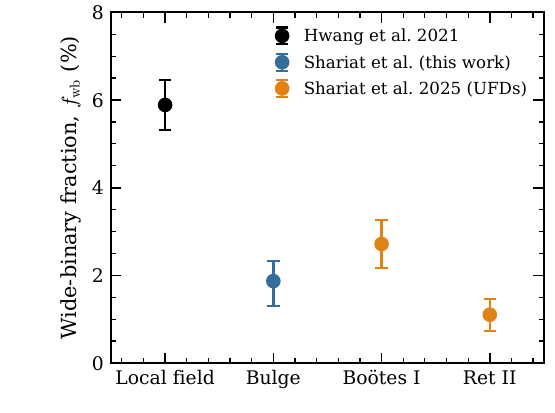}
\caption{Wide-binary fractions in different environments. We compare the fraction of F/G dwarfs in wide binaries {with projected separations of $1{,}000$--$5{,}000$ au} in the bulge (this work), the solar neighborhood \citep{Hwang2021}, and the ultra-faint dwarf galaxies Bo\"otes~I and Reticulum~II \citep{Shariat2025}. Bulge stars have fewer wide companions than stars near the Sun, as expected given the higher stellar density and age.}
\label{fig:wb_fraction}
\end{figure}

Figure~\ref{fig:wb_fraction} compares the bulge wide-binary fraction with those in other environments. Locally, \citet{Hwang2021} measured $7.12\pm0.70\%$ for F/G dwarfs at 1,000--10,000~au. Scaling this value to 1,000--5,000~au with the same $s^{-1.6}$ law gives $5.9\pm0.6\%$. The bulge fraction, $1.9\%$ (1.3--2.3\%), is $\sim30\%$ of this local value. Our selected primaries have a median mass of $0.86\,\Msun$, with 80\% between 0.75 and $1.0\,\Msun$, and an assumed age of 10~Gyr. The local sample includes younger stars \citep{Hwang2021}.

The bulge fraction is comparable to those in the ultrafaint dwarf galaxies Bo\"otes~I and Reticulum~II \citep{Shariat2025}. Extrapolating their measurements to 1,000--5,000~au with the same separation law gives $2.7\pm0.5\%$ and $1.1\pm0.4\%$, respectively. Both galaxies are old, but the dwarf galaxies are more metal-poor ([Fe/H]$\approx-2.5$) and have far lower stellar densities than the bulge \citep{Zoccali2017,Shariat2025}.

\subsection{{Wide binaries as a probe of the dense bulge environment}}\label{subsec:wbenv}

{
The bulge has $\sim30\%$ as many wide companions as expected from the solar-neighborhood population. One possible explanation for this deficit is disruption by encounters with passing stars. These flyby encounters gradually increase a binary's orbital energy until it becomes unbound \citep{BinneyTremaine2008}. For weak, impulsive encounters, the characteristic heating time of a binary with total mass $m_b$ and semimajor axis $a$ is \citep{BinneyTremaine2008,Shariat2025}
\begin{equation}
\begin{split}
t_{\rm dis}\approx{}&14\,{\rm Gyr}
\left(\frac{\ln\Lambda}{11.2}\right)^{-1}
\left(\frac{m_b}{1.4\,\Msun}\right)
\left(\frac{m_p}{0.4\,\Msun}\right)^{-2}\\
&\times\left(\frac{n}{5\,{\rm pc^{-3}}}\right)^{-1}
\left(\frac{\sigma}{190\,\kms}\right)
\left(\frac{a}{2,000\,{\rm au}}\right)^{-1},
\end{split}\label{eq:tdis}
\end{equation}
where $n$ and $m_p$ are the number density and mass of passing stars, $\sigma$ is their relative 1D velocity dispersion\footnote{We adopt $\sigma=\sqrt{2}\times135\approx190~\kms$, assuming that binaries and passing stars have independent velocities drawn from the same isotropic distribution \citep[e.g.,][]{Shariat2025}.}, and $\ln\Lambda$ is the Coulomb logarithm, with $\Lambda=a\sigma^2/[G(m_b/2+m_p)]$ \citep{HamiltonModak2024}.
Wider binaries are more easily disrupted because their binding energy is smaller ($t_{\rm dis} \propto a^{-1}$). For fixed binary parameters,  denser environments and more massive perturbers increase the rate of heating ($t_{\rm dis} \propto n^{-1}m_p^{-2}$). Higher encounter speeds have the opposite effect, where faster flybys transfer less energy to the binary, increasing its survival time ($t_{\rm dis} \propto \sigma$).

The bulge environment differs from the solar neighborhood in several ways that affect binary survival. In our two windows, the stellar mass density is 2.0--3.2~$\Msun\,{\rm pc^{-3}}$ \citep{Launhardt2002}, $\approx45$--$70\times$ the local density of 0.043~$\Msun\,{\rm pc^{-3}}$ \citep[e.g.,][]{McKee2015}. This makes encounters much more frequent. However, the relative velocity dispersion is also $\approx5\times$ higher ($\approx190$ vs. $40\,\kms$; \citealt{Valenti2018,JiangTremaine2010}), so each encounter transfers less energy to the binary. Because $t_{\rm dis}\propto\sigma/n$ (Equation~\ref{eq:tdis}), the higher density dominates: for a binary at 2,000~au, $t_{\rm dis}\approx9$--14~Gyr in these bulge windows, compared with $t_{\rm dis}\approx190$~Gyr near the Sun. Bulge stars are also predominantly old ($\approx10$~Gyr) \citep{Zoccali2003,Clarkson2008}, whereas nearby stars span a wider range of ages. Wide binaries in the bulge are therefore \textit{expected} to be less frequent than in the Galactic field.

To estimate how many binaries survive their history of stellar flybys, we approximate $P_{\rm surv}=\exp(-10\,{\rm Gyr}/t_{\rm dis})$, assuming the environment has not changed over 10~Gyr. Averaging over an initial separation distribution $dN/ds\propto s^{-1.6}$ gives surviving fractions of $0.34$ and $0.36$ in the two windows (see Appendix~\ref{app:encounters} for details), consistent with the $\sim0.3$ observed. It predicts $221$ detectable comoving companions, similar to the observed excess of $196\pm53$. Thus, stellar encounters alone could explain why the bulge contains only $\sim30\%$ as many wide binaries as the solar neighborhood.

The inferred wide-binary fraction is \textit{higher} in Stanek's Window than in the Limiting Window.
Stanek's Window also has a \textit{lower} stellar surface density (Section~\ref{subsec:density}), which would favor the survival of wide binaries. This difference is tentative and not statistically significant ($\approx1\sigma$), and the two windows probe different separation ranges. Revisiting this comparison with Roman will allow us to measure wide-binary fractions across the bulge using a shared selection function to test whether they decline in denser environments.

The bulge may also have started with fewer wide binaries than the solar neighborhood.
Some bulge stars likely formed in dense clusters that later dissolved \citep{Schiavon2017}. In a cluster core with $n\sim10^3\,{\rm pc^{-3}}$ and a relative velocity dispersion of $\sigma\sim10\,\kms$, Equation~(\ref{eq:tdis}) gives $t_{\rm dis}\sim0.01$~Gyr at 2,000~au. However, wide binaries may survive in less dense outskirts or form during cluster dissolution \citep{Kouwenhoven2010}. Cluster-born stars therefore need not lack wide companions. Near the Sun, \citet{Hwang2021} find fewer wide binaries among older and more metal-rich stars, similar to those in the bulge \citep{Zoccali2017}, although other studies find little metallicity dependence beyond $\approx250$~au \citep{ElBadryRix2019,Niu2022,Shariat2025}.

Our encounter model reproduces the observed deficit starting from the local wide-binary fraction, but a lower initial fraction is also allowed. Within this model, the uncertainty on $R$ permits an initial bulge wide-binary fraction up to $\approx40\%$ lower than the local value. Our two fields cannot determine how much of the deficit arose at formation and how much came from later disruption. Encounters should remove wider binaries more readily, especially in denser environments. Measurements across more bulge fields and a wider range of separations would help test this prediction.

If encounters explain most of the deficit, then the bulge formed with a wide-binary population similar to that near the Sun. Wide binaries are also found in much more metal-poor ultrafaint dwarf galaxies \citep[${\rm [Fe/H]}\sim-2.5$;][]{Shariat2025}, and again show similar properties to the local population.
These comparisons suggest that wide binaries form across a broad range of environments and metallicities ($\Delta{\rm [Fe/H]}\sim3$~dex), with similar initial conditions.
Although our measurements concern only wide binaries, they raise the possibility that bulge stars also formed close binaries at rates similar to those of field stars with comparable metallicities.
The close-binary fraction of solar-type stars decreases with increasing metallicity \citep{Moe2019}, so the metal-rich bulge may still have fewer close companions than the solar neighborhood overall.
Roman's photometric and astrometric observations will help characterize these closer companions \citep{ROTAC2025,Lam2026Roman,Eastep2026Roman}.

}

\section{Discussion}\label{sec:discussion}

\subsection{Comparison with Euclid Q2}\label{subsec:whyq2}

The Euclid Quick Data Release 2 (Q2), also known as {\it The Euclid Galactic Bulge Survey} \citep{Beaulieu2026Q2}, provided source catalogs for all nine EGBS fields. They were produced by the standard VIS pipeline, which was designed for survey fields that are more than $100\times$ less dense than the Galactic bulge. \citet{Beaulieu2026Q2} note that these catalogs are incomplete in crowded regions and serve mainly as an astrometric and photometric reference.

We compare the two catalogs in E5, one of the six crowded, low-extinction fields (Table~\ref{tab:q2}) sitting in the middle of the Euclid Bulge footprint (Figure \ref{fig:footprint}).
Over the same 1,694~arcmin$^2$, our catalog contains $17.0$ million stars, and Q2 contains $6.1$ million. The two catalogs contain similar numbers of stars at $\IE<20$, but at $\IE=23$--24 and 24--25 ours contains $7$ and $32$ times more.

Our catalog also provides more precise positions and photometry. We compare the astrometric precision using the same isolated stars observed independently in E5 and E8, following Section~\ref{subsec:astrometry}. Our positional uncertainties are $0.9$ and $1.5$~mas at $\IE=18$ and 22, compared with $1.2$ and $5.2$~mas for Q2. The improvement is modest for bright stars and reaches a factor of $\approx3.5$ at $\IE=22$. Moreover, our VIS magnitudes show 2--3 times less scatter between exposures (Figure~\ref{fig:timedomain}b). Both our positions and magnitudes also agree more closely with HST measurements (Table~\ref{tab:q2}).

We attribute much of this improvement to {\tt DOLPHOT}'s treatment of crowded stars and its simultaneous use of all exposures. Below we discuss four specific differences between the methods that likely contribute the most.

\begin{enumerate}
    \item {\it Source detection.} Q2 detects sources with {\tt SourceExtractor} \citep{Bertin1996} in each 400~s exposure separately. {\tt DOLPHOT} searches for stars using all available exposures and measures their fluxes in the individual images, reporting both combined and per-exposure magnitudes. For an isolated star covered by all 16 exposures, the combined measurement gives $\sim4\times$ larger S/N and reaches $\approx1.5$~mag deeper than a single exposure.

    \item {\it {Background.}} In crowded fields, the light of unresolved stars and the wings of bright stars {raise the estimated background}. \citet{Beaulieu2026Q2} find that this likely sets the Q2 detection threshold in the densest regions. {\tt DOLPHOT} instead {fits the background} separately for each star, $4$--$7$ pixels from its center (Table~\ref{tab:params}), allowing fainter sources to be recovered.

    \item {\it Neighbor subtraction.} Q2 measures each source individually, so light from neighbors can contaminate the measurement. \citet{Beaulieu2026Q2} attribute the 16~mmag scatter between their repeated measurements to this confusion. {\tt DOLPHOT} instead fits each star together with its neighbors \citep[e.g.,][]{Dolphin2000,Dolphin2016}, likely leading to the higher photometric precision in our survey.

    \item {\it Positions and PSFs.} {\tt DOLPHOT} fits one position per star across all exposures, using an empirical PSF for each detector quadrant that is $5\times$ oversampled \citep{Weisz2026AM1}.
    Q2 measures each exposure independently with the public Q1 PSF, which is not oversampled. Oversampling matters here because {blended neighbors} can pull the measured photocenter of a star. {When each exposure is measured on its own, the pull is similar in every exposure, so averaging the 16 Q2 measurements does not remove it.
    {\tt DOLPHOT} instead fits the star and its neighbors together, which separates their PSFs.
    Using a shared position for all exposures also reduces flux variations caused by positional errors, which likely contributes to the lower scatter in our measurements.}
\end{enumerate}

Source detection explains a substantial part of the difference in catalog depth. \citet{Beaulieu2026Q2} demonstrate this in a crowded region around the microlensing event OGLE-2005-BLG-390. The Q2 catalog contains 7,962 stars in this region. Searching the same single exposure with a standard star-finding algorithm yielded 18,792 stars, increasing to 31,693 in the combined image of all 16 exposures. The observations are identical in each case, so these gains come from improved source detection and stacking the existing exposures.
\citet{Weisz2026AM1} found the same effect in the sparse globular cluster AM-1. There, {\tt DOLPHOT} reached 1--1.5~mag deeper than the Q1 catalog and found $9\times$ as many sources. They predicted an even larger gain in crowded fields such as the bulge, which our catalog confirms ($\sim30\times$ more faint stars than Q2).

The gains in depth, photometric precision, and astrometric precision are crucial for using the Euclid Bulge catalog as a resource for the Roman GBTDS. In the five Roman fields, the mean extinction is $A_{\IE}\approx3.3$~mag (Section~\ref{subsec:roman}), so bulge turnoff stars ($I_{\rm E,0}=18.5$--20.5) appear at $\IE\approx22$--24. Q2 recovers $<50\%$ of the stars at these magnitudes, whereas our catalog recovers most of them (Table~\ref{tab:q2}). For these stars, our magnitudes are $3\times$ more precise, and our positions are $3.5\times$ more precise at $\IE=22$. The higher astrometric precision will improve proper motions measured between Euclid and Roman. Our catalog therefore provides the earlier epoch of positions, magnitudes, and light curves for the main-sequence stars that Roman will monitor (Section~\ref{subsec:roman}).

\subsection{Implications for Roman}\label{subsec:roman}
{Our Euclid catalog provides an early astrometric epoch across the five Roman bulge fields, complementing the high-resolution HST imaging from THOR \citep{Terry2026THOR}.}
Combined with later Roman or Euclid positions separated by $\gtrsim5$~yr, our 0.7~mas precision at $\IE\approx18$ is sensitive to proper motions near 0.1~mas~yr$^{-1}$ (Section~\ref{subsec:astrometry}).
{These proper motions would help separate disk and bulge stars across the Roman bulge field and test candidate wide binaries (Section~\ref{sec:binaries}).}
The longer baseline would also reveal astrometric binaries with periods of decades, whose orbital motion appears nearly linear over the Roman survey alone \citep{Lam2026Roman,Eastep2026Roman}. For example, a $1\,\Msun$ star orbiting a $10\,\Msun$ black hole at 20~au ($P\approx27$~yr) moves at $\approx0.5$~mas~yr$^{-1}$ on a 2.2~mas orbit, $5\times$ our proper-motion precision.

The proper motions would also help identify the lenses of microlensing events, both those already detected by OGLE \citep{Mroz2019} and those Roman will soon detect \citep{Penny2019,Johnson2020}. After an event, a luminous lens separates from its source, and their optical fluxes and relative motion, combined with the light curve, constrain the lens mass and distance \citep{Bennett2007,Bachelet2022,Terry2026THOR}. For past microlensing events, a candidate lens must trace back to the source position at the event time.

The light curves add a time-domain epoch before Roman (Section~\ref{subsec:lightcurves}). Each star has up to $16$ measurements over 2.2~hr in 2025 (up to $24$ over 13.6~hr in field overlaps), with a precision of 5--50~mmag at $\IE=18$--24. Roman will observe the same stars every $\approx12$~min for months at a time over several years \citep{ROTAC2025}, and the Euclid epoch helps extend these light curves back by several years. This longer baseline could help measure changes in the periods of short-period variables (e.g., eclipsing binaries).
Most importantly, the Euclid measurements record a baseline brightness of each star, against which Roman can measure any later brightening or dimming, such as from microlensing or an eclipse.

Our catalog also predicts how many stars Roman will observe in the GBTDS. Extinction in Roman's F146 band (0.93--2.0~$\mu$m) is only $\approx30\%$ that in VIS for our adopted extinction law (Section~\ref{subsec:dust}). In the five Roman bulge fields, the mean extinction is $A_{\IE}\approx3.3$~mag but only $\approx0.95$~mag in F146, so Roman reaches lower-mass stars through the same dust. To forecast the counts, we calibrate a model population with our measured star counts. We start from the completeness-corrected density of turnoff stars ($18.5\leq I_{\rm E,0}<20.5$) in each sky patch within the five fields (Section~\ref{subsec:density}). For the $\approx8\%$ of the area that is too extincted to measure (Figure \ref{fig:density}), we adopt the median density of its field. We model the bulge as a 10~Gyr MIST v2.5 population at 8.2~kpc with the metallicity distribution of \citet{Zoccali2017}, applying our measured IMF slope down to $0.5\,\Msun$. This model sets the ratio of all stars to turnoff stars in each patch. We compute each star's F146 magnitude from the mean of its MIST Euclid $J$ and $H$ magnitudes, adding the F146 extinction of its patch.

This analysis predicts that the five Roman fields (1.34~deg$^2$) contain $\approx1.2\times10^8$ stars with F146$\,<23$~AB, down to $\approx0.55\,\Msun$. Fainter stars lie below our measured mass range. Extending the IMF with a slope of $-1.3$ below $0.5\,\Msun$ \citep{Kroupa2001} gives $\approx2.6\times10^8$ stars with F146$\,<25$, down to $\approx0.37\,\Msun$, while a slope of $-0.8$ gives $2.2\times10^8$. Roman's five bulge fields will therefore contain $\sim10^8$ stars down to $0.55\,\Msun$ and $(2$--$3)\times10^8$ stars brighter than F146$\,=25$. For comparison, Euclid detects $4.7\times10^7$ sources at ${\rm S/N}\geq5$ in the same area. In total, we predict that Roman will observe $(1.2$--$2.6)\times10^8$ stars in its five bulge fields, depending on its depth (F146$\,=23$--25) and the IMF below $0.5\,\Msun$.

The corrected luminosity functions (Figure~\ref{fig:lf}) also test the Galactic models used for microlensing forecasts \citep{Penny2019,Koshimoto2021}. Synthetic stars can be passed through our measured selection function (Section~\ref{subsec:ast}) to predict detected VIS counts, including losses and magnitude migration. Their dust must be placed at the stars' distances, because foreground extinction affects both the counts and their interpretation \citep{Terry2020,Huston2026}. The Roman fields are $1.33\times$ as dense as Stanek's Window (Section~\ref{subsec:density}), and \citet{Terry2020} found 40\% fewer bulge stars in SWEEPS \citep{Calamida2015} than in Stanek's Window at $I=19.5$--23.5. If that ratio holds for our stars, the Roman fields are $\approx2.2\times$ as dense as SWEEPS, close to the estimate of \citet{Terry2026THOR}. Previous yield predictions calibrated their Galactic models to star counts in SWEEPS \citep{Penny2019}, so our counts provide a direct calibration across the Roman fields. If lens and source densities both follow these counts, the event rate per unit area is $\approx1.8\times$ that in Stanek's Window.

\section{Conclusions}\label{sec:conclusions}

The Galactic bulge accounts for $\sim30\%$ of the Milky Way's stellar mass \citep{BlandHawthorn2016}. Its dense and diverse stellar population preserves a record of the Galaxy's formation and assembly.
Severe crowding and extinction have limited deep, resolved studies of this population. Extending these studies across the bulge requires deep, high-angular-resolution surveys over a wide field of view. The Euclid Galactic Bulge Survey provides this combination, imaging 5.1~deg$^2$ of the inner bulge at $0.13''$ resolution and covering nearly all of the Roman GBTDS bulge fields.
We analyze these data to present {\it The Deep Euclid Bulge Survey}, a catalog of $\approx150$ million stars from crowded-field photometry and astrometry across the Galactic bulge.
After characterizing the catalog's completeness and sensitivity, we use it to measure stellar surface densities, constrain the IMF, and search for wide binaries. Our main results are summarized as follows:

\begin{enumerate}
    \item {\it Catalog:} Using the crowded field photometry package {\tt DOLPHOT} \citep{Weisz2026AM1}, we identify 169 million sources with ${\rm S/N}\geq5$ ($\approx150$ million distinct stars) across the nine fields (Figures~\ref{fig:footprint} and \ref{fig:maps}). Compared with the public Q2 catalog in E5, our catalog contains $\sim3\times$ more sources, and reaches 2--3~mag deeper (Table~\ref{tab:q2}). {An HST cross-match confirms most of our additional detections at $\IE=23$--24 are real stars (Appendix~\ref{app:hst_counterparts}).} {The catalog and supporting data are available on \href{https://doi.org/10.5281/zenodo.24666436}{Zenodo}.}

    \item {\it Completeness and luminosity functions:} The catalog reaches $50\%$ completeness at $\IE=23.9$--24.5 in the crowded fields and $\IE=25.1$--26.5 in the dustier fields near the Galactic plane (Figure~\ref{fig:lf}, middle). After correcting for incompleteness and blending, the luminosity functions keep rising to the faintest magnitudes we measure, $\IE\approx25$ in the crowded fields and 26.5 in E3 (Figure~\ref{fig:lf}, right).

    \item {\it Astrometric precision:} By calibrating to {\it Gaia} DR3, our catalog achieves an astrometric precision of $0.7$~mas at $\IE\approx18$ and $2.8$~mas at $\IE\approx24.3$ (Figure~\ref{fig:astrometry}). Dividing the exposure scatter by $\sqrt{N}$ underestimates the uncertainties by a factor of 1.2--2.6 because some errors are shared between exposures.

    \item {\it Light curves:} We construct VIS light curves from the individual exposures, with up to 16 measurements over 2.2~hr, or up to 24 over 13.6~hr where fields overlap (Figure~\ref{fig:timedomain}).
    The photometric uncertainty of a single exposure is 5~mmag at $\IE=18$ and rises to 50~mmag at $\IE=24$. We recover 5,663 known OGLE variables including microlensing events and periodic variables, such as $\delta$~Scuti, RR~Lyrae, eclipsing, and ellipsoidal variables.

    \item {\it Stellar density across the bulge:} Correcting for extinction and incompleteness, we map the density of stars near the bulge turnoff ($\approx0.75$--$1\,\Msun$) across the survey (Figure~\ref{fig:density}). The density rises by a factor of $2.4$ from $b=-3^\circ$ to $-1^\circ$.
    In projected distance from the Galactic Center, it falls from $\approx6{,}500$ stars per arcmin$^2$ at 150--200~pc to $\approx2{,}700$ at 400--450~pc.

    \item {\it A constant IMF:} By forward modeling the stellar population -- including the bulge metallicity distribution, survey depth, and unresolved binaries -- we find IMF slopes of $\alpha=-2.31$ to $-2.50$ over 0.66--0.84~$\Msun$, with a mean of $-2.39\pm0.05$ (Figure~\ref{fig:imf}). This agrees with the \citet{Kroupa2001} and \citet{Salpeter1955} slopes and with earlier HST measurements, with uncertainties 4--5$\times$ smaller per field. The slope is constant across all fields, showing no significant trends with position or stellar density.

    \item {\it Proper motions over 20 years:} Combining HST images from 2004/2005 with Euclid and HST/THOR in 2025, we measure relative proper motions in Stanek's Window and the Limiting Window (Figure~\ref{fig:wb_zoom}). Their uncertainties are $\sigma_\mu =0.11$~mas~yr$^{-1}$ at $\IE=18$--21 and $\sigma_\mu =0.27$~mas~yr$^{-1}$ at $\IE=21$--23, $10$--$30\times$ smaller than the bulge velocity dispersion. These proper motions allow us to separate foreground disk stars from bulge stars: requiring $\mu_{l*}<0$ keeps $\sim50\%$ of the bulge stars while filtering out the vast majority of foreground disk stars (Figure~\ref{fig:wb_select}).

    \item {\it Wide binaries in the bulge:} Using the derived proper motions, we find an excess of close, comoving pairs over chance alignments in both windows (Figure~\ref{fig:wb_excess}).
    The excess is strongest at $|\Delta\mu| \leq 0.1$~mas~yr$^{-1}$, where close pairs are $\approx2\times$ as common as expected by chance, providing evidence for wide binaries in the Galactic bulge.

    Comparing this excess with the local wide-binary population, we infer an intrinsic binary fraction of $\fwb=1.9\%$ (1.3--2.3\%) at 1,000--5,000~au, roughly one-third of that in the solar neighborhood (Figure~\ref{fig:wb_fraction}).

    These bulge regions are $\approx45$--$70\times$ denser than the solar neighborhood. At these densities, stellar flyby encounters would unbind $\approx65\%$ of wide binaries over 10~Gyr, consistent with the observed deficit. Bulge stars may therefore have formed wide binaries at rates similar to the solar neighborhood initially, with later encounters reducing their abundance. This similarity raises the possibility that bulge and local stars also share similar close-binary populations.

    \item {\it Implications for Roman:}
    \begin{enumerate}
        \item {\it {An early astrometric epoch}:} Combined with Roman positions taken $\gtrsim5$~yr later, the catalog gives proper motions with $\sigma_\mu=0.1$~mas~yr$^{-1}$ across the Roman fields. This can be used to separate disk and bulge stars, identify microlensing sources, and reveal astrometric binaries with decade-long orbital periods.

        \item {\it Early light curves:} Several years before Roman begins observing, the Euclid light curves record the baseline brightness and hour-scale variability of each star. Roman can then measure changes against them, such as microlensing brightening or period changes in periodic variables.

        \item {\it Star counts:} Using our completeness-corrected sample, we predict that Roman will observe $(1.2$--$2.6)\times10^8$ stars in its five bulge fields for limiting magnitudes of F146$\,=23$--25~AB (Section \ref{subsec:roman}).

    \end{enumerate}
\end{enumerate}

\section*{Data availability}
{The Euclid source catalog, light curves, artificial-star tests, completeness tables, and proper motions are publicly available on Zenodo at \url{https://doi.org/10.5281/zenodo.24666436}.}
The Euclid Q2 images are available from the ESA Euclid archive and the NASA/IPAC Infrared Science Archive. The THOR HST catalog \citep{Terry2026THOR} is available from MAST. {\it Gaia} DR3 is available from the ESA {\it Gaia} archive. The catalog release includes the photometry and light curves for all sources.

\section*{acknowledgments}
C.S. acknowledges support from the Department of Energy Computational Science Graduate Fellowship. This material is based upon work supported by the U.S. Department of Energy, Office of Science, Office of Advanced Scientific Computing Research, under Award Number DE-SC0026073.

This work uses data from the Euclid mission of the European Space Agency, released in Euclid Quick Data Release Q2, and observations made with the NASA/ESA Hubble Space Telescope obtained from MAST. This work has made use of data from the European Space Agency (ESA) mission {\it Gaia} (\url{https://www.cosmos.esa.int/gaia}), processed by the {\it Gaia} Data Processing and Analysis Consortium (DPAC, \url{https://www.cosmos.esa.int/web/gaia/dpac/consortium}). Funding for the DPAC has been provided by national institutions, in particular the institutions participating in the {\it Gaia} Multilateral Agreement.

\facilities{Euclid (VIS), HST (ACS, WFC3)}
\software{This work made use of \texttt{OverCite} \citep{Shariat2026}, an in-editor citation tool for \LaTeX. {\tt DOLPHOT} \citep{Dolphin2000,Dolphin2016}, Astropy \citep{Astropy2022}, NumPy \citep{Harris2020}, SciPy \citep{Virtanen2020}, Matplotlib \citep{Hunter2007}.
OpenAI Codex was used to assist code development and figure preparation. The authors verified all results and accept responsibility for the intellectual integrity of the presented work.
}

\appendix
\renewcommand{\theHequation}{appendix.\Alph{section}.\arabic{equation}}

\section{{Spatial coverage of the astrometric PSF stars}}\label{app:astpsf}

\begin{figure}
\centering
\includegraphics[width=0.99\linewidth]{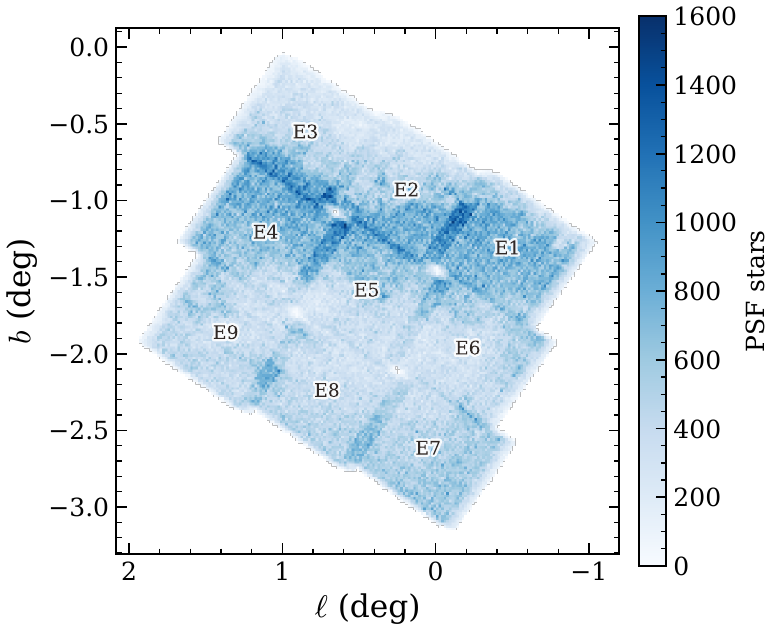}
\caption{{Spatial distribution of the stars used to construct the astrometric PSFs. Color shows the number of stellar images per $1'\times1'$ bin, counting each usable exposure of a star separately. The PSF stars sample all detector quadrants across the nine fields.}}
\label{fig:astpsf}
\end{figure}

{Figure~\ref{fig:astpsf} shows the spatial distribution of stars used to construct the astrometric PSFs. Each star contributes a small, sky-subtracted image (cutout) from each usable exposure. Combining observations of many stars, we obtain a median of 6,600 cutouts per detector quadrant per field, from which we construct each PSF.}

{To test how well these stars sample the detectors, we divide each $3.4'\times3.4'$ quadrant into an $8\times8$ grid and count the cutouts in each cell. Every $26''\times26''$ cell across all nine fields contains at least six cutouts, ensuring that no region of the detector is left unsampled.}
{Regions with fewer PSF stars also tend to have larger astrometric transformation uncertainties (Figure~\ref{fig:astrometry}, right).}

\section{{Pair excess as a function of separation and proper motion}}\label{app:pairmap}

\begin{figure*}
\centering
\includegraphics[width=0.99\textwidth]{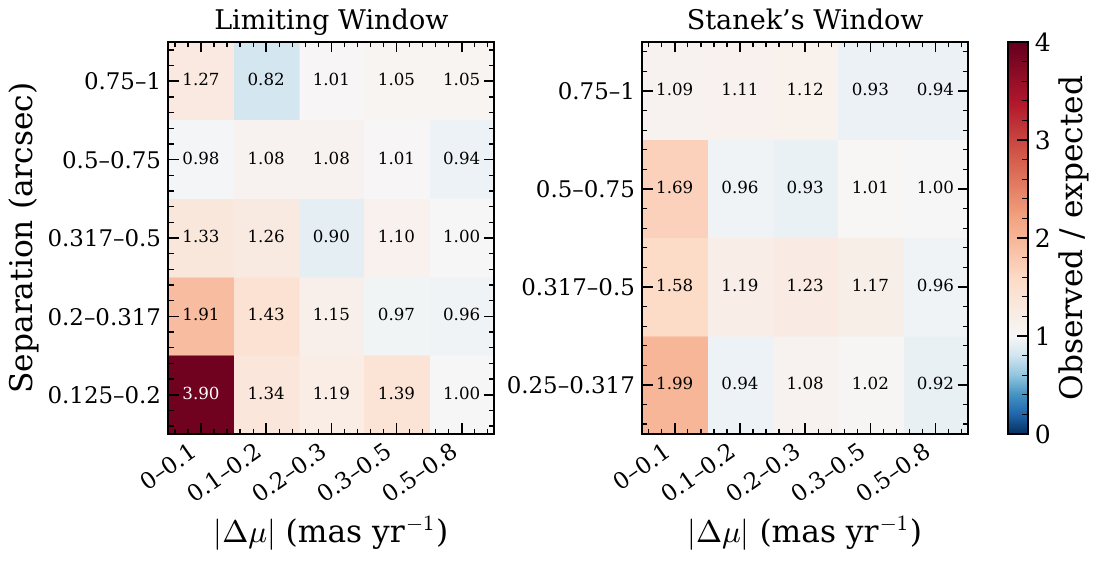}
\caption{{Ratio of observed pairs to expected chance alignments as a function of angular separation and relative proper motion, for companions within 2~mag of their primaries. In each separation bin, we estimate the chance counts from neighbors at $1$--$2''$ and normalize them to the observed counts at $|\Delta\mu|=0.8$--$3$~mas~yr$^{-1}$. Red indicates an excess of pairs, while blue indicates a deficit.
In both windows, the fractional excess is largest at the smallest separations and proper-motion differences, as expected for a population of wide binaries.}
}
\label{fig:pairmap}
\end{figure*}

{Figure~\ref{fig:pairmap} shows the ratio of observed pairs to expected chance alignments as a function of angular separation and relative proper motion. In both windows, the excess is strongest at the smallest separations and $|\Delta\mu|<0.1$~mas~yr$^{-1}$, where the observed counts are $3.9$ and $2.0$ times those expected by chance in the Limiting and Stanek's Windows, respectively. The ratios are generally closer to unity at larger separations and proper-motion differences, although Stanek's Window also shows an excess at $0.5$--$0.75''$ in the lowest proper-motion bin.}

\section{Wide Binary Modeling}\label{app:wb_modeling}
\subsection{Disruption by stellar encounters}\label{app:encounters}

The encounter curves in Figure~\ref{fig:wb_excess} show the predicted evolution of an initial $dN/ds\propto s^{-1.6}$ population over 10~Gyr, using Equation~(\ref{eq:tdis}) and the parameters in Section~\ref{subsec:wbenv}. We approximate $a=s$ and adopt an exponential survival probability, $P_{\rm surv}=\exp(-t/t_{\rm dis})$, since $t_{\rm dis}=|E|/\dot E$ is a heating timescale \citep[e.g.,][]{Modak2023,HamiltonModak2024}.

We estimate the stellar density along the central axis of the bar using \citet{Launhardt2002}: $\rho=8\exp(-|z|/220~{\rm pc})\,\Msun\,{\rm pc^{-3}}$, where $|z|=8.2~{\rm kpc}\tan|b|$ and $n=\rho/m_p$. For each angular-separation bin, we average $P_{\rm surv}$ over the assumed separation distribution at 8.2~kpc. This gives surviving fractions of 0.344 and 0.357 in the two HST windows.

This simple model holds the stellar density and velocity distribution fixed for 10~Gyr. It also neglects the tidal field of the Galaxy, but this effect is small. The Galaxy pulls a binary apart only if its separation exceeds the Jacobi radius, $r_{\rm J}\approx r\,(m_b/3M)^{1/3}$, where $r$ is the binary's distance from the Galactic center, $m_b$ is the binary mass, and $M$ is the Galactic mass enclosed within $r$. Our systems lie at $r\gtrsim200$~pc. Even if the entire $1.4\times10^9\,\Msun$ nuclear stellar disk \citep{Launhardt2002} lay within this distance, a $1.4\,\Msun$ binary would have $r_{\rm J}\approx3\times10^4$~au. This is $\approx7$ times wider than our widest pairs, so Galactic tides are negligible.

The model also assumes that every star is at the densest point of its sightline, 8.2~kpc away, for its whole life. In reality, many stars lie in front of or behind this point, and their orbits move them through denser and sparser regions. To test this, we place 600 stars per window along the sightline, in proportion to the bulge density, with random velocities of $\approx100$--$125~\kms$ \citep{Valenti2018}. We integrate their orbits for 2~Gyr in the \citet{McMillan2017} potential using \texttt{galpy} \citep{Bovy2015}, with and without a rotating bar, and compute each star's survival from its orbit-averaged density. The surviving fractions become 0.61 and 0.58 without the bar, and 0.40 with it. Survival rises because the average star sees only $\approx55$--$60\%$ of the peak density. The bar lowers it because it is denser along these sightlines. These predictions match the observed $R$ in Stanek's Window but exceed it by $\approx1$--$4\sigma$ in the Limiting Window. {This orbit calculation} still neglects the evolution of the bar and the mass distribution of the perturbers (heating scales as $nm_p^2$).

{In a separate calculation, we draw binary distances from the volume-weighted bulge density along each sightline \citep{Launhardt2002,McMillan2017,Koshimoto2021}. Using the lower local densities increases binary survival. Adding white dwarfs and stellar-mass black holes \citep[e.g.,][]{Shariat2025}, along with neutron stars, increases heating at fixed total stellar mass density and reduces survival. With both effects and disk perturbers included, the four models predict 162--213 detectable companions, compared with the observed excess of $196\pm53$.}

\subsection{Systematic uncertainties of the companion excess}\label{app:wbsys}\label{app:alternatives}

{We test how chance alignments, the separation range, the assumed bulge age, and foreground contamination affect the companion excess and the inferred wide-binary fraction.} All of them still provide a positive wide-binary fraction of a few percent, supporting the discovery of a wide binary population in the bulge.

{\it Chance alignments.} We estimate chance alignments from unrelated neighbors at $1$--$2''$ and scale their counts to the close-pair sample using stars with $|\Delta\mu|=0.8$--3~mas~yr$^{-1}$ (Section~\ref{subsec:cpm}). We test how $R$ depends on the neighbor separations and the proper-motion range used for this scaling. For these tests, we use companions within $1$~mag and $2$~mag of the primary, which give the same result for $R$. Varying the separation and proper-motion ranges gives $R=0.20$--$0.28$ in the Limiting Window and $0.39$--$0.49$ in Stanek's Window. Our adopted choices give $R=0.25$ and $0.43$, respectively, consistent with the fiducial estimate.

{\it Separation range.} The Limiting Window searches separations of $0.125$--$0.5''$, while Stanek's Window searches $0.25$--$0.5''$. The only separation bin that both windows share is $0.317$--$0.5''$ (2,600--4,100~au). Using only this bin gives $R=0.55\pm0.19$ and $\fwb=3.6\pm1.2\%$, compared with $R=0.29\pm0.08$ and $\fwb=1.9\%$ for the full ranges. This bin contains the largest excess in both windows, so this choice changes $\fwb$ by nearly a factor of two, again reinforcing the existence of a bound wide binary population.

{\it Age and magnitudes.} Assuming ages of 8 or 12~Gyr instead of 10~Gyr gives $R=0.22$--0.26 in the Limiting Window and 0.39--0.47 in Stanek's Window, consistent with our fiducial result.

\begin{figure*}
\centering
\includegraphics[width=\textwidth]{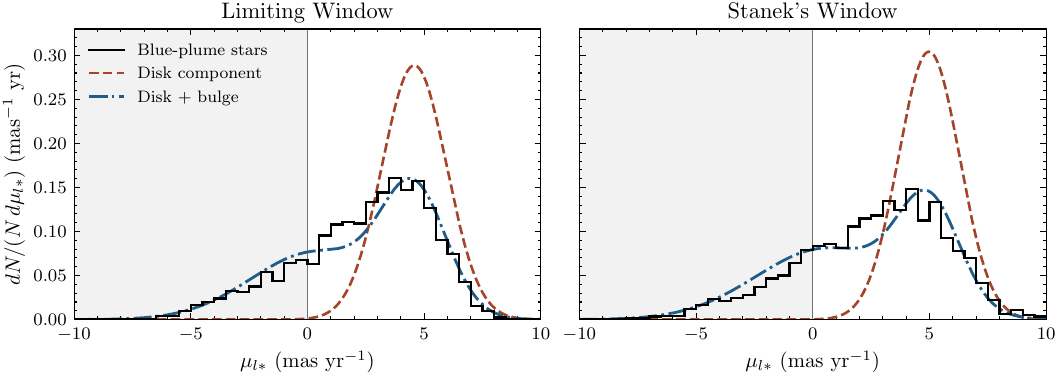}
\caption{{Longitude proper-motion distributions of stars in the blue-plume boxes of Figure~\ref{fig:wb_select}. The dashed curve shows the fitted disk component. The dash-dotted curve shows the mixture of the disk and bulge components. We hold their shapes fixed and fit their relative weights to the plume. The shaded region marks the adopted proper-motion cut for wide-binary primaries. The proper-motion distribution of the blue plume is better reproduced when we include a contribution from the bulge population.}}
\label{fig:plume_pm}
\end{figure*}

{\textit{Foreground contamination.} To check how well our proper-motion cut separates disk and bulge stars, we examine the longitude proper motions of stars in the blue-plume boxes of Figure~\ref{fig:wb_select}. In both windows, 20--21\% of these stars have $\mu_{l*}<0$, compared with $<0.1\%$ predicted by the fitted disk component (Figure~\ref{fig:plume_pm}). A mixture of the disk and bulge components better reproduces the observed distribution, suggesting that the blue plume also contains bulge stars.
These stars may include blue stragglers \citep{Clarkson2011}, younger bulge stars near their main-sequence turnoff \citep{Bensby2017,Bernard2018}, and blue horizontal-branch stars at the bright end of the selection \citep{Peterson2001}.
}

{We test the sensitivity of the wide-binary fraction to foreground contamination in two ways. First, we apply a stricter proper-motion cut of $\mu_{l*}<-2$~mas~yr$^{-1}$, similar to that of \citet{Calamida2015}. This removes 54\% of the Bulge primaries and removes nearly all foreground disk stars (Figure \ref{fig:plume_pm}). The combined wide-binary fraction barely changes from $1.9\%$ ($1.3$--$2.3\%$) to $2.0\%$ ($1.4$--$2.6\%$). Second, we assume that 20\% of the selected primaries are foreground stars. Keeping the recovery model fixed, we infer a wide-binary fraction of $1.5\%$ if these stars have the same companion excess per primary as stars with $\mu_{l*}>+3$~mas~yr$^{-1}$, and $2.3\%$ if they contribute no wide companions. Both estimates are consistent with our fiducial results and $3\times$ smaller than the solar-neighborhood value of $5.9\pm0.6\%$ over $1{,}000$--$5{,}000$~au (Section~\ref{subsec:wbf}).}

\subsection{From the companion excess to a wide-binary fraction}\label{app:binarydistributions}

Section~\ref{subsec:wbf} compares the observed excess with the number expected for a local-like population. Here we describe how we convert the excess into a wide-binary fraction, $\fwb$.

We call each star that passes our bulge selection (Section~\ref{subsec:bulgesel}) a `primary', and we search around it for comoving companions. The model must therefore predict how many companions we would detect per observed primary. We simulate single stars and binaries, letting a fraction $F$ of systems have a companion at 500--50,000~au. A single star contributes zero or one primary, and a binary contributes zero, one, or two, depending on how many of its stars pass the selection. We split the primaries into bins $k$ of magnitude and extinction. In each bin, $S_k$ and $B_k$ are the numbers of selected primaries per simulated single star and per simulated binary, and $L_k$ is the number of detected companions per simulated binary after the selection of Section~\ref{subsec:wbf}. The predicted number of detected companions is then
\begin{equation}
\langle N_c\rangle
=\sum_k N_{p,k}\,\frac{n_{c,k}}{n_{p,k}}
=\sum_k N_{p,k}\,\frac{F L_k}{(1-F)S_k+F B_k},
\label{eq:nc}
\end{equation}
where $N_{p,k}$ is the number of observed primaries in bin $k$. The numerator, $n_{c,k}=FL_k$, is the number of detected companions per simulated system. The denominator, $n_{p,k}=(1-F)S_k+FB_k$, is the number of selected primaries per simulated system. Their ratio is the number of detected companions per primary, which we scale to the observed primaries.

We find $F$ by evaluating Equation~(\ref{eq:nc}) for trial values and choosing the one that matches the observed excess in each window. The local population corresponds to $F=13.5\%$, which is the 7.1\% at 1,000--10,000~au \citep{Raghavan2010,Hwang2021} assuming the $s^{-1.6}$ law over 500--50,000~au. With this value, the model predicts $415$ and $218$ companions in the Limiting and Stanek's Windows (Section~\ref{subsec:wbf}). The prediction rises in proportion to $F$, so the {\it observed} excesses of $101$ and $95$ companions require $F=3.2\%$ and $5.9\%$. To estimate the uncertainty, we repeat this for each of the 1,000 bootstrap resamplings of the excess (Section~\ref{subsec:cpm}).

Finally, we convert $F$ into $\fwb$, the fraction of selected stars with a companion at 1,000--5,000~au. This gives $\fwb=1.5\%$ ($0.9$--$2.1\%$) and $2.8\%$ ($1.7$--$3.8\%$), where the ranges are the 16th--84th percentiles of the bootstrap values. $\fwb$ differs from $F$ because it counts stars rather than systems and covers a narrower separation range.

We also test two assumptions about the binaries. First, we replace the separation distribution $dN/ds\propto s^{-1.6}$ with the flatter \"Opik law, $dN/ds\propto s^{-1}$ \citep[e.g.,][]{Andrews2017TGAS}. Over the full Limiting Window range (0.125--$0.5''$, 1,000--4,100~au), which covers most of 1,000--5,000~au, this raises $\fwb$ from 1.5\% to 1.6\%, a change much smaller than the uncertainty. If we fit only the outer separations, 0.25--$0.5''$ (2,050--4,100~au), the fraction must be extrapolated down to 1,000~au, and the \"Opik law lowers $\fwb$ by a factor of $\approx1.2$.
Second, a flat mass-ratio distribution lowers the bulge fraction by a factor of $\approx1.8$. However, it would also lower the local fraction, because our model is scaled to reproduce the {\it Gaia} companion rate of nearby stars (Section~\ref{subsec:wbf}). As a result, the ratio between the bulge and local fractions depends little on the assumed mass-ratio distribution. This further motivates our choice to calibrate the model to the local population.

\section{{Purity of the Euclid catalog}}\label{app:hst_counterparts}

Our catalog contains substantially more faint sources than the published Q2 release. To test whether these additional sources are real, we match our sources to the HST/THOR catalog \citep{Terry2026THOR}. The comparison covers 89.4~arcmin$^2$ across eight HST footprints in E1, E4, E5, and E6.
We first select sources covered by at least two Euclid exposures with no Q2 detection within $0.2''$ in any of the 16 exposures of their field. After correcting for chance alignments, we find that 119,200 (64\%) of these sources at $\IE=23$--24 have HST counterparts, with another 16,500 at $\IE=24$--25.

\begin{figure}
\centering
\includegraphics[width=\columnwidth]{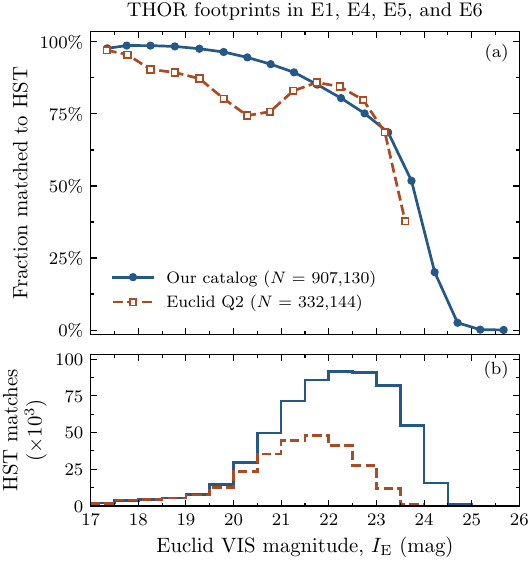}
\caption{{HST counterparts to sources in our catalog and Q2 across eight THOR footprints. (a) Fraction of sources with HST counterparts, shown for 0.5-mag bins containing at least 100 sources. Error bars span the 16th--84th percentiles from bootstrap resampling of $20''$ sky patches. The legend gives the source counts over $17\leq\IE<26$ before HST matching. (b) Number of sources with HST counterparts per 0.5-mag bin. The large number of additional faint sources independently detected by HST demonstrates that our gain in depth over Q2 reflects the recovery of real stars.}}
\label{fig:purity}
\end{figure}

Figure~\ref{fig:purity} compares the fraction and number of sources with HST counterparts in both Euclid catalogs. At $\IE=23$--24, our catalog contains $11\times$ as many sources with HST counterparts as Q2, with match fractions of $61\%$ and $65\%$, respectively. However, most Q2 sources in this magnitude bin are near its bright end, where HST is more complete. When we reweight our sources to match the Q2 magnitude distribution in 0.1-mag bins, our match fraction rises to 68\%.

The fraction of sources with HST counterparts decreases toward faint magnitudes, in part because our catalog reaches deeper than HST. For example, {the} HST artificial-star tests reach 50\% completeness at $\mathrm{F814W}\approx22.3$~mag \citep{Terry2026THOR}. Stars near this limit have a median measured $\IE=23.16$. Our artificial-star tests in the same footprint reach 50\% completeness at $\IE=24.32$, requiring recovered magnitudes to be within 0.5~mag of their input values. Although the different filters and photometric reductions complicate a direct comparison, these tests suggest that our catalog reaches $\approx1.2$~mag deeper in this pointing. The absence of an HST counterpart is therefore not necessarily evidence of a spurious detection.

\bibliography{references}{}

\begin{thebibliography}{}
\expandafter\ifx\csname natexlab\endcsname\relax\def\natexlab#1{#1}\fi
\providecommand{\url}[1]{\href{#1}{#1}}
\providecommand{\dodoi}[1]{doi:~\href{http://doi.org/#1}{\nolinkurl{#1}}}
\providecommand{\doeprint}[1]{\href{http://ascl.net/#1}{\nolinkurl{http://ascl.net/#1}}}
\providecommand{\doarXiv}[1]{\href{https://arxiv.org/abs/#1}{\nolinkurl{https://arxiv.org/abs/#1}}}

\bibitem[{{Alonso Luna} {et~al.}(2023){Alonso Luna}, Marchetti, Rejkuba, \&
  Minniti}]{AlonsoLuna2023}
{Alonso Luna}, A., Marchetti, T., Rejkuba, M., \& Minniti, D. 2023, Astronomy
  \& Astrophysics, 677, A185, \dodoi{10.1051/0004-6361/202346257}

\bibitem[{Anderson \& King(2000)}]{AndersonKing2000}
Anderson, J., \& King, I.~R. 2000, PASP, 112, 1360, \dodoi{10.1086/316632}

\bibitem[{Andrews {et~al.}(2017)Andrews, Chanam\'{e}, \&
  Ag\"{u}eros}]{Andrews2017TGAS}
Andrews, J.~J., Chanam\'{e}, J., \& Ag\"{u}eros, M.~A. 2017, Monthly Notices of
  the Royal Astronomical Society, 472, 675, \dodoi{10.1093/mnras/stx2000}

\bibitem[{Bachelet {et~al.}(2022)Bachelet, Specht, Penny, Hundertmark, Awiphan,
  Beaulieu, Dominik, Kerins, {et~al.}}]{Bachelet2022}
Bachelet, E., Specht, D., Penny, M., {et~al.} 2022, Astronomy \& Astrophysics,
  664, A136, \dodoi{10.1051/0004-6361/202140351}

\bibitem[{Beaulieu {et~al.}(2026)Beaulieu, Bachelet, Gilles, Ranc, Rektsini,
  Kerins, Penny, Verma, {et~al.}}]{Beaulieu2026Q2}
Beaulieu, J.-P., Bachelet, E., Gilles, M., {et~al.} 2026, arXiv e-prints,
  \dodoi{10.48550/arXiv.2606.25883}

\bibitem[{Bennett {et~al.}(2007)Bennett, Anderson, \& Gaudi}]{Bennett2007}
Bennett, D.~P., Anderson, J., \& Gaudi, B.~S. 2007, The Astrophysical Journal,
  660, 781, \dodoi{10.1086/513013}

\bibitem[{{Bensby} {et~al.}(2017){Bensby}, {Feltzing}, {Gould}, {Yee},
  {Johnson}, {Asplund}, {Mel{\'e}ndez}, {Lucatello}, {Howes}, {McWilliam},
  {Udalski}, {Szyma{\'n}ski}, {Soszy{\'n}ski}, {Poleski}, {Wyrzykowski},
  {Ulaczyk}, {Koz{\l}owski}, {Pietrukowicz}, {Skowron}, {Mr{\'o}z}, {Pawlak},
  {Abe}, {Asakura}, {Bhattacharya}, {Bond}, {Bennett}, {Hirao}, {Nagakane},
  {Koshimoto}, {Sumi}, {Suzuki}, \& {Tristram}}]{Bensby2017}
{Bensby}, T., {Feltzing}, S., {Gould}, A., {et~al.} 2017, \aap, 605, A89,
  \dodoi{10.1051/0004-6361/201730560}

\bibitem[{{Bernard} {et~al.}(2018){Bernard}, {Schultheis}, {Di Matteo}, {Hill},
  {Haywood}, \& {Calamida}}]{Bernard2018}
{Bernard}, E.~J., {Schultheis}, M., {Di Matteo}, P., {et~al.} 2018, \mnras,
  477, 3507, \dodoi{10.1093/mnras/sty902}

\bibitem[{Bertin \& Arnouts(1996)}]{Bertin1996}
Bertin, E., \& Arnouts, S. 1996, A\&AS, 117, 393, \dodoi{10.1051/aas:1996164}

\bibitem[{Binney \& Tremaine(2008)}]{BinneyTremaine2008}
Binney, J., \& Tremaine, S. 2008, {Galactic Dynamics: Second Edition}
  (Princeton, NJ: Princeton University Press)

\bibitem[{{Bland-Hawthorn} \& {Gerhard}(2016)}]{BlandHawthorn2016}
{Bland-Hawthorn}, J., \& {Gerhard}, O. 2016, \araa, 54, 529,
  \dodoi{10.1146/annurev-astro-081915-023441}

\bibitem[{{Bovy}(2015)}]{Bovy2015}
{Bovy}, J. 2015, \apjs, 216, 29, \dodoi{10.1088/0067-0049/216/2/29}

\bibitem[{Bressan {et~al.}(2012)Bressan, Marigo, Girardi, Salasnich, Dal~Cero,
  Rubele, \& Nanni}]{Bressan2012}
Bressan, A., Marigo, P., Girardi, L., {et~al.} 2012, Monthly Notices of the
  Royal Astronomical Society, 427, 127,
  \dodoi{10.1111/j.1365-2966.2012.21948.x}

\bibitem[{Calamida {et~al.}(2015)Calamida, Sahu, Casertano, Anderson, Cassisi,
  Gennaro, Cignoni, Brown, {et~al.}}]{Calamida2015}
Calamida, A., Sahu, K.~C., Casertano, S., {et~al.} 2015, The Astrophysical
  Journal, 810, 8, \dodoi{10.1088/0004-637x/810/1/8}

\bibitem[{Chen {et~al.}(2014)Chen, Girardi, Bressan, {et~al.}}]{Chen2014}
Chen, Y., Girardi, L., Bressan, A., {et~al.} 2014, Monthly Notices of the Royal
  Astronomical Society, 444, 2525, \dodoi{10.1093/mnras/stu1605}

\bibitem[{Choi {et~al.}(2016)Choi, Dotter, Conroy, Cantiello, Paxton, \&
  Johnson}]{Choi2016}
Choi, J., Dotter, A., Conroy, C., {et~al.} 2016, The Astrophysical Journal,
  823, 102, \dodoi{10.3847/0004-637x/823/2/102}

\bibitem[{Clarkson {et~al.}(2008)Clarkson, Sahu, Anderson, Smith, Brown, Rich,
  {et~al.}}]{Clarkson2008}
Clarkson, W., Sahu, K., Anderson, J., {et~al.} 2008, ApJ, 684, 1110,
  \dodoi{10.1086/590378}

\bibitem[{{Clarkson} {et~al.}(2011){Clarkson}, {Sahu}, {Anderson}, {Rich},
  {Smith}, {Brown}, {Bond}, {Livio}, {Minniti}, {Renzini}, \&
  {Zoccali}}]{Clarkson2011}
{Clarkson}, W.~I., {Sahu}, K.~C., {Anderson}, J., {et~al.} 2011, \apj, 735, 37,
  \dodoi{10.1088/0004-637X/735/1/37}

\bibitem[{Cohen {et~al.}(2026)Cohen, Gennaro, Correnti, McQuinn, \&
  Chandra}]{Cohen2026SMCIMF}
Cohen, R.~E., Gennaro, M., Correnti, M., McQuinn, K. B.~W., \& Chandra, V.
  2026, \apj, 1000, 151, \dodoi{10.3847/1538-4357/ae4720}

\bibitem[{Cordoni {et~al.}(2023)Cordoni, Milone, Marino,
  {et~al.}}]{Cordoni2023}
Cordoni, G., Milone, A.~P., Marino, A.~F., {et~al.} 2023, Astronomy and
  Astrophysics, 672, A29, \dodoi{10.1051/0004-6361/202245457}

\bibitem[{Dalcanton {et~al.}(2012)Dalcanton, Williams, Lang, Lauer, Kalirai,
  Seth, Dolphin, Rosenfield, {et~al.}}]{Dalcanton2012PHAT}
Dalcanton, J.~J., Williams, B.~F., Lang, D., {et~al.} 2012, The Astrophysical
  Journal Supplement Series, 200, 18, \dodoi{10.1088/0067-0049/200/2/18}

\bibitem[{Ding {et~al.}(2026)Ding, Gennaro, Avila, {et~al.}}]{Ding2026BooIMF}
Ding, K., Gennaro, M., Avila, R.~J., {et~al.} 2026, \apj, 1009, 94,
  \dodoi{10.3847/1538-4357/ae9f3e}

\bibitem[{Dolphin(2016)}]{Dolphin2016}
Dolphin, A. 2016, {DOLPHOT: Stellar photometry}, Astrophysics Source Code
  Library, record ascl:1608.013.
\newblock \url{https://ascl.net/1608.013}

\bibitem[{Dolphin(2000)}]{Dolphin2000}
Dolphin, A.~E. 2000, Publications of the Astronomical Society of the Pacific,
  112, 1383, \dodoi{10.1086/316630}

\bibitem[{Dotter(2016)}]{Dotter2016}
Dotter, A. 2016, The Astrophysical Journal Supplement Series, 222, 8,
  \dodoi{10.3847/0067-0049/222/1/8}

\bibitem[{Dotter {et~al.}(2026)Dotter, Bauer, Park, Conroy, Milone, Joyce, \&
  Cantiello}]{Dotter2026}
Dotter, A., Bauer, E.~B., Park, M., {et~al.} 2026, The Astrophysical Journal
  Supplement Series, 283, 64, \dodoi{10.3847/1538-4365/ae48f3}

\bibitem[{Duquennoy \& Mayor(1991)}]{Duquennoy1991}
Duquennoy, A., \& Mayor, M. 1991, Astronomy and Astrophysics, 248, 485

\bibitem[{Eastep {et~al.}(2026)Eastep, Eldridge, \& Bray}]{Eastep2026Roman}
Eastep, E., Eldridge, J.~J., \& Bray, J.~C. 2026, Quiescent and Interacting
  Compact Remnant Binary Populations in the Space Telescope Era.
\newblock \doarXiv{2608.27792}

\bibitem[{{El-Badry}(2024)}]{ElBadry2024}
{El-Badry}, K. 2024, \nar, 98, 101694, \dodoi{10.1016/j.newar.2024.101694}

\bibitem[{El-Badry \& Rix(2018)}]{ElBadryRix2018}
El-Badry, K., \& Rix, H.-W. 2018, Monthly Notices of the Royal Astronomical
  Society, 480, 4884, \dodoi{10.1093/mnras/sty2186}

\bibitem[{El-Badry \& Rix(2019)}]{ElBadryRix2019}
---. 2019, Monthly Notices of the Royal Astronomical Society: Letters, 482,
  L139, \dodoi{10.1093/mnrasl/sly206}

\bibitem[{El-Badry {et~al.}(2021)El-Badry, Rix, \& Heintz}]{ElBadry2021}
El-Badry, K., Rix, H.-W., \& Heintz, T.~M. 2021, Monthly Notices of the Royal
  Astronomical Society, 506, 2269, \dodoi{10.1093/mnras/stab323}

\bibitem[{El-Badry {et~al.}(2019)El-Badry, Rix, Tian, Duch{\^e}ne, \&
  Moe}]{ElBadry2019twins}
El-Badry, K., Rix, H.-W., Tian, H., Duch{\^e}ne, G., \& Moe, M. 2019, Monthly
  Notices of the Royal Astronomical Society, 489, 5822,
  \dodoi{10.1093/mnras/stz2480}

\bibitem[{El-Badry {et~al.}(2017)El-Badry, Weisz, \& Quataert}]{ElBadry2017IMF}
El-Badry, K., Weisz, D.~R., \& Quataert, E. 2017, \mnras, 468, 319,
  \dodoi{10.1093/mnras/stx436}

\bibitem[{{Euclid Collaboration} {et~al.}(2025{\natexlab{a}}){Euclid
  Collaboration}, Mellier, {Abdurro'uf}, Acevedo~Barroso, Ach{\'u}carro,
  Adamek, Adam, Addison, {et~al.}}]{Mellier2025}
{Euclid Collaboration}, Mellier, Y., {Abdurro'uf}, {et~al.} 2025{\natexlab{a}},
  Astronomy \& Astrophysics, 697, A1, \dodoi{10.1051/0004-6361/202450810}

\bibitem[{{Euclid Collaboration} {et~al.}(2025{\natexlab{b}}){Euclid
  Collaboration}, Cropper, Al-Bahlawan, Amiaux, Awan, Azzollini, Benson,
  Berthe, {et~al.}}]{Cropper2025VIS}
{Euclid Collaboration}, Cropper, M.~S., Al-Bahlawan, A., {et~al.}
  2025{\natexlab{b}}, Astronomy \& Astrophysics, 697, A2,
  \dodoi{10.1051/0004-6361/202450996}

\bibitem[{{Gaia Collaboration} {et~al.}(2023){Gaia Collaboration}, Vallenari,
  Brown, Prusti, de~Bruijne, Arenou, Babusiaux, Biermann, {et~al.}}]{Gaia2023}
{Gaia Collaboration}, Vallenari, A., Brown, A. G.~A., {et~al.} 2023, Astronomy
  \& Astrophysics, 674, A1, \dodoi{10.1051/0004-6361/202243940}

\bibitem[{Gautam {et~al.}(2024)Gautam, Do, Ghez, Chu, {et~al.}}]{Gautam2024}
Gautam, A.~K., Do, T., Ghez, A.~M., Chu, D.~S., {et~al.} 2024, The
  Astrophysical Journal, 964, 164, \dodoi{10.3847/1538-4357/ad26e6}

\bibitem[{Gull {et~al.}(2025)Gull, Weisz, El-Badry, Henneco, Savino,
  {et~al.}}]{Gull2025}
Gull, M., Weisz, D.~R., El-Badry, K., {et~al.} 2025, The Astrophysical Journal,
  986, 25, \dodoi{10.3847/1538-4357/adca39}

\bibitem[{Hamilton \& Modak(2024)}]{HamiltonModak2024}
Hamilton, C., \& Modak, S. 2024, Monthly Notices of the Royal Astronomical
  Society, 532, 2425, \dodoi{10.1093/mnras/stae1654}

\bibitem[{Harris {et~al.}(2020)Harris, Millman, van~der Walt, Gommers,
  Virtanen, Cournapeau, Wieser, Taylor, {et~al.}}]{Harris2020}
Harris, C.~R., Millman, K.~J., van~der Walt, S.~J., {et~al.} 2020, Nature, 585,
  357, \dodoi{10.1038/s41586-020-2649-2}

\bibitem[{{Hennebelle} \& {Chabrier}(2008)}]{Hennebelle2008}
{Hennebelle}, P., \& {Chabrier}, G. 2008, \apj, 684, 395,
  \dodoi{10.1086/589916}

\bibitem[{Hidalgo {et~al.}(2018)Hidalgo, Pietrinferni, Cassisi,
  {et~al.}}]{Hidalgo2018}
Hidalgo, S.~L., Pietrinferni, A., Cassisi, S., {et~al.} 2018, The Astrophysical
  Journal, 856, 125, \dodoi{10.3847/1538-4357/aab158}

\bibitem[{Holtzman {et~al.}(1998)Holtzman, Watson, Baum, Grillmair, Groth,
  Light, Lynds, \& O'Neil}]{Holtzman1998}
Holtzman, J.~A., Watson, A.~M., Baum, W.~A., {et~al.} 1998, The Astronomical
  Journal, 115, 1946, \dodoi{10.1086/300336}

\bibitem[{Hopkins(2013)}]{Hopkins2013IMF}
Hopkins, P.~F. 2013, \mnras, 433, 170, \dodoi{10.1093/mnras/stt713}

\bibitem[{Hosek {et~al.}(2025)Hosek, Do, Martinez, Lewis-Merrill, Ghez, Lu,
  Sakai, \& Anderson}]{Hosek2025}
Hosek, Jr., M.~W., Do, T., Martinez, G.~D., {et~al.} 2025, arXiv e-prints,
  arXiv:2506.19933, \dodoi{10.48550/arXiv.2506.19933}

\bibitem[{Hunter(2007)}]{Hunter2007}
Hunter, J.~D. 2007, Computing in Science \& Engineering, 9, 90,
  \dodoi{10.1109/mcse.2007.55}

\bibitem[{Huston {et~al.}(2026)Huston, Crisp, Newman, Patlak, Penny,
  Kl\"{u}ter, Johnson, McGill, Smith, Karkour, Abrams, Boyajian, Fernandes,
  Gaudi, Kerins, Lam, Lu, McGee, Calchi~Novati, Stassun, Terry, Tiburcio,
  Verma, \& Zohrabi}]{Huston2026}
Huston, M.~J., Crisp, A.~L., Newman, M., {et~al.} 2026, The Astronomical
  Journal, 172, 94, \dodoi{10.3847/1538-3881/ae8156}

\bibitem[{Hwang {et~al.}(2021)Hwang, Ting, Schlaufman, Zakamska, \&
  Wyse}]{Hwang2021}
Hwang, H.-C., Ting, Y.-S., Schlaufman, K.~C., Zakamska, N.~L., \& Wyse, R.
  F.~G. 2021, Monthly Notices of the Royal Astronomical Society, 501, 4329,
  \dodoi{10.1093/mnras/staa3854}

\bibitem[{Hwang {et~al.}(2022)Hwang, Ting, Conroy, Zakamska, El-Badry, Cargile,
  Zaritsky, Chandra, {et~al.}}]{Hwang2022H3}
Hwang, H.-C., Ting, Y.-S., Conroy, C., {et~al.} 2022, Monthly Notices of the
  Royal Astronomical Society, 513, 754, \dodoi{10.1093/mnras/stac650}

\bibitem[{Jiang \& Tremaine(2010)}]{JiangTremaine2010}
Jiang, Y.-F., \& Tremaine, S. 2010, Monthly Notices of the Royal Astronomical
  Society, 401, 977, \dodoi{10.1111/j.1365-2966.2009.15744.x}

\bibitem[{Johnson {et~al.}(2020)Johnson, Penny, Gaudi, {et~al.}}]{Johnson2020}
Johnson, S.~A., Penny, M., Gaudi, B.~S., {et~al.} 2020, The Astronomical
  Journal, 160, 123, \dodoi{10.3847/1538-3881/aba75b}

\bibitem[{{Koshimoto} {et~al.}(2021){Koshimoto}, {Baba}, \&
  {Bennett}}]{Koshimoto2021}
{Koshimoto}, N., {Baba}, J., \& {Bennett}, D.~P. 2021, The Astrophysical
  Journal, 917, 78, \dodoi{10.3847/1538-4357/ac07a8}

\bibitem[{{Kouwenhoven} {et~al.}(2010){Kouwenhoven}, {Goodwin}, {Parker},
  {Davies}, {Malmberg}, \& {Kroupa}}]{Kouwenhoven2010}
{Kouwenhoven}, M.~B.~N., {Goodwin}, S.~P., {Parker}, R.~J., {et~al.} 2010,
  \mnras, 404, 1835, \dodoi{10.1111/j.1365-2966.2010.16399.x}

\bibitem[{Kroupa(2001)}]{Kroupa2001}
Kroupa, P. 2001, Monthly Notices of the Royal Astronomical Society, 322, 231,
  \dodoi{10.1046/j.1365-8711.2001.04022.x}

\bibitem[{Lam {et~al.}(2026)Lam, Lu, El-Badry, Seth, Simon, Abrams, Bellini,
  Hosek, \& McGill}]{Lam2026Roman}
Lam, C.~Y., Lu, J.~R., El-Badry, K., {et~al.} 2026, {Black hole astrometric
  binaries in the Roman Galactic Bulge Time Domain Survey}.
\newblock \doarXiv{2608.24998}

\bibitem[{Launhardt {et~al.}(2002)Launhardt, Zylka, \& Mezger}]{Launhardt2002}
Launhardt, R., Zylka, R., \& Mezger, P.~G. 2002, Astronomy \& Astrophysics,
  384, 112, \dodoi{10.1051/0004-6361:20020017}

\bibitem[{Legnardi {et~al.}(2026)Legnardi, Muratore, Milone,
  {et~al.}}]{Legnardi2026LMC}
Legnardi, M.~V., Muratore, F., Milone, A.~P., {et~al.} 2026, \aap, 713, A99,
  \dodoi{10.1051/0004-6361/202661382}

\bibitem[{McKee {et~al.}(2015)McKee, Parravano, \& Hollenbach}]{McKee2015}
McKee, C.~F., Parravano, A., \& Hollenbach, D.~J. 2015, The Astrophysical
  Journal, 814, 13, \dodoi{10.1088/0004-637x/814/1/13}

\bibitem[{McMillan(2017)}]{McMillan2017}
McMillan, P.~J. 2017, Monthly Notices of the Royal Astronomical Society, 465,
  76, \dodoi{10.1093/mnras/stw2759}

\bibitem[{Milone {et~al.}(2012)Milone, Piotto, Bedin, {et~al.}}]{Milone2012}
Milone, A.~P., Piotto, G., Bedin, L.~R., {et~al.} 2012, Astronomy and
  Astrophysics, 540, A16, \dodoi{10.1051/0004-6361/201016384}

\bibitem[{Minor {et~al.}(2019)Minor, Pace, Marshall, {et~al.}}]{Minor2019}
Minor, Q.~E., Pace, A.~B., Marshall, J.~L., {et~al.} 2019, Monthly Notices of
  the Royal Astronomical Society, 487, 2961, \dodoi{10.1093/mnras/stz1468}

\bibitem[{{Modak} \& {Hamilton}(2023)}]{Modak2023}
{Modak}, S., \& {Hamilton}, C. 2023, \mnras, 524, 3102,
  \dodoi{10.1093/mnras/stad2073}

\bibitem[{Moe \& Di~Stefano(2013)}]{Moe2013}
Moe, M., \& Di~Stefano, R. 2013, The Astrophysical Journal, 778, 95,
  \dodoi{10.1088/0004-637X/778/2/95}

\bibitem[{Moe \& Di~Stefano(2017)}]{MoeDiStefano2017}
---. 2017, The Astrophysical Journal Supplement Series, 230, 15,
  \dodoi{10.3847/1538-4365/aa6fb6}

\bibitem[{Moe {et~al.}(2019)Moe, Kratter, \& Badenes}]{Moe2019}
Moe, M., Kratter, K.~M., \& Badenes, C. 2019, The Astrophysical Journal, 875,
  61, \dodoi{10.3847/1538-4357/ab0d88}

\bibitem[{{Mr{\'o}z} {et~al.}(2019){Mr{\'o}z}, Udalski, Skowron, Szyma{\'n}ski,
  Soszy{\'n}ski, Wyrzykowski, {et~al.}}]{Mroz2019}
{Mr{\'o}z}, P., Udalski, A., Skowron, J., {et~al.} 2019, The Astrophysical
  Journal Supplement Series, 244, 29, \dodoi{10.3847/1538-4365/ab426b}

\bibitem[{{NASA Goddard Space Flight Center}(2025)}]{RomanWFI2025}
{NASA Goddard Space Flight Center}. 2025, {Roman Wide Field Instrument
  Performance, v1.3},
  \url{https://roman.gsfc.nasa.gov/science/WFI_technical.html}

\bibitem[{Nataf {et~al.}(2013)Nataf, Gould, Fouqu{\'e}, Gonzalez, Johnson,
  Skowron, Udalski, Szyma{\'n}ski, {et~al.}}]{Nataf2013}
Nataf, D.~M., Gould, A., Fouqu{\'e}, P., {et~al.} 2013, The Astrophysical
  Journal, 769, 88, \dodoi{10.1088/0004-637x/769/2/88}

\bibitem[{Nguyen {et~al.}(2022)Nguyen, Costa, Girardi, {et~al.}}]{Nguyen2022}
Nguyen, C.~T., Costa, G., Girardi, L., {et~al.} 2022, Astronomy and
  Astrophysics, 665, A126, \dodoi{10.1051/0004-6361/202244166}

\bibitem[{Niu {et~al.}(2022)Niu, Yuan, Wang, \& Liu}]{Niu2022}
Niu, Z., Yuan, H., Wang, Y., \& Liu, J. 2022, The Astrophysical Journal, 931,
  124, \dodoi{10.3847/1538-4357/ac6c84}

\bibitem[{Penny {et~al.}(2019)Penny, Gaudi, Kerins, Rattenbury, Mao, Robin, \&
  Calchi~Novati}]{Penny2019}
Penny, M.~T., Gaudi, B.~S., Kerins, E., {et~al.} 2019, The Astrophysical
  Journal Supplement Series, 241, 3, \dodoi{10.3847/1538-4365/aafb69}

\bibitem[{{Peterson} {et~al.}(2001){Peterson}, {Terndrup}, {Sadler}, \&
  {Walker}}]{Peterson2001}
{Peterson}, R.~C., {Terndrup}, D.~M., {Sadler}, E.~M., \& {Walker}, A.~R. 2001,
  \apj, 547, 240, \dodoi{10.1086/318334}

\bibitem[{Pfuhl {et~al.}(2014)Pfuhl, Alexander, Gillessen, Martins,
  {et~al.}}]{Pfuhl2014}
Pfuhl, O., Alexander, T., Gillessen, S., Martins, F., {et~al.} 2014, The
  Astrophysical Journal, 782, 101, \dodoi{10.1088/0004-637X/782/2/101}

\bibitem[{Pietrukowicz {et~al.}(2020)Pietrukowicz, Soszy{\'n}ski, Netzel,
  Wrona, Udalski, Szyma{\'n}ski, Poleski, Koz{\l}owski, Skowron, Ulaczyk,
  Skowron, Mr{\'o}z, Rybicki, Iwanek, \& Gromadzki}]{Pietrukowicz2020}
Pietrukowicz, P., Soszy{\'n}ski, I., Netzel, H., {et~al.} 2020, Acta
  Astronomica, 70, 241

\bibitem[{Raghavan {et~al.}(2010)Raghavan, McAlister, Henry, Latham, Marcy,
  Mason, Gies, White, {et~al.}}]{Raghavan2010}
Raghavan, D., McAlister, H.~A., Henry, T.~J., {et~al.} 2010, The Astrophysical
  Journal Supplement Series, 190, 1, \dodoi{10.1088/0067-0049/190/1/1}

\bibitem[{{Roman Observations Time Allocation Committee} \& {Core Community
  Survey Definition Committees}(2025)}]{ROTAC2025}
{Roman Observations Time Allocation Committee}, \& {Core Community Survey
  Definition Committees}. 2025, arXiv e-prints,
  \dodoi{10.48550/arXiv.2505.10574}

\bibitem[{Safarzadeh {et~al.}(2022)Safarzadeh, Simon, \& Loeb}]{Safarzadeh2022}
Safarzadeh, M., Simon, J.~D., \& Loeb, A. 2022, The Astrophysical Journal, 930,
  54, \dodoi{10.3847/1538-4357/ac626e}

\bibitem[{Salpeter(1955)}]{Salpeter1955}
Salpeter, E.~E. 1955, The Astrophysical Journal, 121, 161,
  \dodoi{10.1086/145971}

\bibitem[{Schiavon {et~al.}(2017)Schiavon, Zamora, Carrera, Lucatello, Robin,
  {et~al.}}]{Schiavon2017}
Schiavon, R.~P., Zamora, O., Carrera, R., {et~al.} 2017, MNRAS, 465, 501,
  \dodoi{10.1093/mnras/stw2162}

\bibitem[{{Shariat}(2026)}]{Shariat2026}
{Shariat}, C. 2026, Research Notes of the American Astronomical Society, 10,
  86, \dodoi{10.3847/2515-5172/ae5dbc}

\bibitem[{Shariat {et~al.}(2026)Shariat, El-Badry, Gull, Weisz, Conroy, \&
  Savino}]{Shariat2026M51}
Shariat, C., El-Badry, K., Gull, M., {et~al.} 2026, arXiv e-prints.
\newblock \doarXiv{2609.19268}

\bibitem[{Shariat {et~al.}(2025)Shariat, El-Badry, Gennaro, Ding, Simon, Avila,
  Calamida, Cassisi, {et~al.}}]{Shariat2025}
Shariat, C., El-Badry, K., Gennaro, M., {et~al.} 2025, Publications of the
  Astronomical Society of the Pacific, 137, 104103,
  \dodoi{10.1088/1538-3873/ae11d2}

\bibitem[{Skrutskie {et~al.}(2006)Skrutskie, Cutri, Stiening, Weinberg,
  Schneider, Carpenter, Beichman, Capps, {et~al.}}]{Skrutskie2006}
Skrutskie, M.~F., Cutri, R.~M., Stiening, R., {et~al.} 2006, The Astronomical
  Journal, 131, 1163, \dodoi{10.1086/498708}

\bibitem[{Sollima {et~al.}(2007)Sollima, Beccari, Ferraro,
  {et~al.}}]{Sollima2007}
Sollima, A., Beccari, G., Ferraro, F.~R., {et~al.} 2007, Monthly Notices of the
  Royal Astronomical Society, 380, 781,
  \dodoi{10.1111/j.1365-2966.2007.12116.x}

\bibitem[{Soszy{\'n}ski {et~al.}(2014)Soszy{\'n}ski, Udalski, Szyma{\'n}ski,
  Pietrukowicz, Mr{\'o}z, Skowron, Koz{\l}owski, Poleski, Skowron,
  Pietrzy{\'n}ski, Wyrzykowski, Ulaczyk, \& Kubiak}]{Soszynski2014}
Soszy{\'n}ski, I., Udalski, A., Szyma{\'n}ski, M.~K., {et~al.} 2014, Acta
  Astronomica, 64, 177

\bibitem[{Soszy{\'n}ski {et~al.}(2016)Soszy{\'n}ski, Pawlak, Pietrukowicz,
  Udalski, Szyma{\'n}ski, Wyrzykowski, Ulaczyk, Poleski, Koz{\l}owski, Skowron,
  Skowron, Mr{\'o}z, \& Hamanowicz}]{Soszynski2016}
Soszy{\'n}ski, I., Pawlak, M., Pietrukowicz, P., {et~al.} 2016, Acta
  Astronomica, 66, 405

\bibitem[{Soszy{\'n}ski {et~al.}(2019)Soszy{\'n}ski, Udalski, Wrona,
  Szyma{\'n}ski, Pietrukowicz, Skowron, Skowron, Poleski, Koz{\l}owski,
  Mr{\'o}z, Ulaczyk, Rybicki, Iwanek, \& Gromadzki}]{Soszynski2019}
Soszy{\'n}ski, I., Udalski, A., Wrona, M., {et~al.} 2019, Acta Astronomica, 69,
  321

\bibitem[{Spencer {et~al.}(2018)Spencer, Mateo, Olszewski, Walker,
  {et~al.}}]{Spencer2018}
Spencer, M.~E., Mateo, M., Olszewski, E.~W., Walker, M.~G., {et~al.} 2018, The
  Astronomical Journal, 156, 257, \dodoi{10.3847/1538-3881/aae3e4}

\bibitem[{Stanek(1998)}]{Stanek1998}
Stanek, K.~Z. 1998, {Using the DIRBE/IRAS All-Sky Reddening Map To Select
  Low-Reddening Windows Near the Galactic Plane}.
\newblock \doarXiv{astro-ph/9802307}

\bibitem[{Surot {et~al.}(2020)Surot, Valenti, Gonzalez, Zoccali, S{\"o}kmen,
  Hidalgo, \& Minniti}]{Surot2020}
Surot, F., Valenti, E., Gonzalez, O.~A., {et~al.} 2020, Astronomy \&
  Astrophysics, 644, A140, \dodoi{10.1051/0004-6361/202038346}

\bibitem[{{Terry} {et~al.}(2020){Terry}, {Barry}, {Bennett}, {Bhattacharya},
  {Anderson}, \& {Penny}}]{Terry2020}
{Terry}, S.~K., {Barry}, R.~K., {Bennett}, D.~P., {et~al.} 2020, The
  Astrophysical Journal, 889, 126, \dodoi{10.3847/1538-4357/ab629b}

\bibitem[{Terry {et~al.}(2026)Terry, Anderson, Beichman, Bennett, Bhattacharya,
  Beaulieu, Gaudi, Green, {et~al.}}]{Terry2026THOR}
Terry, S.~K., Anderson, J., Beichman, C.~A., {et~al.} 2026, The Astrophysical
  Journal Letters, 1003, L1, \dodoi{10.3847/2041-8213/ae53e8}

\bibitem[{{The Astropy Collaboration} {et~al.}(2022){The Astropy
  Collaboration}, Price-Whelan, Lim, Earl, Starkman, Bradley, Shupe, Patil,
  {et~al.}}]{Astropy2022}
{The Astropy Collaboration}, Price-Whelan, A.~M., Lim, P.~L., {et~al.} 2022,
  The Astrophysical Journal, 935, 167, \dodoi{10.3847/1538-4357/ac7c74}

\bibitem[{{The GRAVITY Collaboration} {et~al.}(2019){The GRAVITY
  Collaboration}, Abuter, Amorim, Baub{\"o}ck, Berger, Bonnet, Brandner,
  Cl{\'e}net, {et~al.}}]{GRAVITY2019}
{The GRAVITY Collaboration}, Abuter, R., Amorim, A., {et~al.} 2019, Astronomy
  \& Astrophysics, 625, L10, \dodoi{10.1051/0004-6361/201935656}

\bibitem[{Udalski(2003)}]{Udalski2003}
Udalski, A. 2003, Acta Astronomica, 53, 291

\bibitem[{Valenti {et~al.}(2016)Valenti, Zoccali, Gonzalez, Minniti,
  Alonso-Garc{\'i}a, Marchetti, Hempel, Renzini, {et~al.}}]{Valenti2016}
Valenti, E., Zoccali, M., Gonzalez, O.~A., {et~al.} 2016, Astronomy \&
  Astrophysics, 587, L6, \dodoi{10.1051/0004-6361/201527500}

\bibitem[{Valenti {et~al.}(2018)Valenti, Zoccali, Mucciarelli, Gonzalez, Surot,
  Minniti, Rejkuba, Pasquini, {et~al.}}]{Valenti2018}
Valenti, E., Zoccali, M., Mucciarelli, A., {et~al.} 2018, Astronomy \&
  Astrophysics, 616, A83, \dodoi{10.1051/0004-6361/201832905}

\bibitem[{van~den Berg {et~al.}(2009)van~den Berg, Hong, \&
  Grindlay}]{vandenBerg2009}
van~den Berg, M., Hong, J., \& Grindlay, J.~E. 2009, The Astrophysical Journal,
  700, 1702, \dodoi{10.1088/0004-637X/700/2/1702}

\bibitem[{Virtanen {et~al.}(2020)Virtanen, Gommers, Oliphant, Haberland, Reddy,
  Cournapeau, Burovski, Peterson, {et~al.}}]{Virtanen2020}
Virtanen, P., Gommers, R., Oliphant, T.~E., {et~al.} 2020, Nature Methods, 17,
  261, \dodoi{10.1038/s41592-019-0686-2}

\bibitem[{{Wegg} \& {Gerhard}(2013)}]{Wegg2013}
{Wegg}, C., \& {Gerhard}, O. 2013, Monthly Notices of the Royal Astronomical
  Society, 435, 1874, \dodoi{10.1093/mnras/stt1376}

\bibitem[{Wegg {et~al.}(2017)Wegg, Gerhard, \& Portail}]{Wegg2017}
Wegg, C., Gerhard, O., \& Portail, M. 2017, The Astrophysical Journal Letters,
  843, L5, \dodoi{10.3847/2041-8213/aa794e}

\bibitem[{Weisz {et~al.}(2026)Weisz, Savino, Dolphin, Durbin, Lee, \&
  Skillman}]{Weisz2026AM1}
Weisz, D.~R., Savino, A., Dolphin, A.~E., {et~al.} 2026, A DOLPHOT/Euclid Study
  of the Resolved, Faint Outer Milky Way Globular Cluster AM-1.
\newblock \doarXiv{2611.10127}

\bibitem[{{Weisz} {et~al.}(2026){Weisz}, {Savino}, \& {Skillman}}]{Weisz2026}
{Weisz}, D.~R., {Savino}, A., \& {Skillman}, E.~D. 2026, arXiv e-prints,
  arXiv:2610.36040, \dodoi{10.48550/arXiv.2610.36040}

\bibitem[{Weisz {et~al.}(2024)Weisz, Dolphin, Savino, McQuinn, Newman,
  Williams, Kallivayalil, Anderson, {et~al.}}]{Weisz2024}
Weisz, D.~R., Dolphin, A.~E., Savino, A., {et~al.} 2024, The Astrophysical
  Journal Supplement Series, 271, 47, \dodoi{10.3847/1538-4365/ad2600}

\bibitem[{Williams {et~al.}(2014)Williams, Lang, Dalcanton, Dolphin, Weisz,
  Bell, Bianchi, Byler, {et~al.}}]{Williams2014}
Williams, B.~F., Lang, D., Dalcanton, J.~J., {et~al.} 2014, The Astrophysical
  Journal Supplement Series, 215, 9, \dodoi{10.1088/0067-0049/215/1/9}

\bibitem[{Zoccali {et~al.}(2000)Zoccali, Cassisi, Frogel, Gould, Ortolani,
  Renzini, Rich, \& Stephens}]{Zoccali2000}
Zoccali, M., Cassisi, S., Frogel, J.~A., {et~al.} 2000, The Astrophysical
  Journal, 530, 418, \dodoi{10.1086/308359}

\bibitem[{{Zoccali} {et~al.}(2017){Zoccali}, {Vasquez}, {Gonzalez},
  {et~al.}}]{Zoccali2017}
{Zoccali}, M., {Vasquez}, S., {Gonzalez}, O.~A., {et~al.} 2017, Astronomy \&
  Astrophysics, 599, A12, \dodoi{10.1051/0004-6361/201629805}

\bibitem[{Zoccali {et~al.}(2003)Zoccali, Renzini, Ortolani, Greggio, Saviane,
  Cassisi, Rejkuba, Barbuy, Rich, \& Bica}]{Zoccali2003}
Zoccali, M., Renzini, A., Ortolani, S., {et~al.} 2003, A\&A, 399, 931,
  \dodoi{10.1051/0004-6361:20021604}

\end{thebibliography}
\bibliographystyle{aasjournal}

\end{document}